\PassOptionsToPackage{hyphens}{url}
\documentclass[aps,prxlife,twocolumn,superscriptaddress,longbibliography]{revtex4-2}

\usepackage{amsmath}
\usepackage{amssymb}
\usepackage{graphicx}
\usepackage{xcolor}
\usepackage{enumitem}
\usepackage{colortbl}
\usepackage{array}
\newcolumntype{L}[1]{>{\raggedright\arraybackslash}p{#1}}
\newcolumntype{I}{>{\centering\arraybackslash}p{0.30in}}
\definecolor{bandbase}{RGB}{251,235,194}
\definecolor{bandq0}{RGB}{253,241,222}
\definecolor{bandq1}{RGB}{228,238,248}
\definecolor{bandq2}{RGB}{207,223,242}
\definecolor{tierC}{RGB}{0,114,178}
\definecolor{tierA}{RGB}{0,158,115}
\definecolor{tierP}{RGB}{213,94,0}
\newcommand{\prop}[1]{\leavevmode{\itshape #1}}
\makeatletter
\newcommand{\ic}[1]{\@nameuse{ic@#1}}
\@namedef{ic@hex}{\raisebox{-0.8ex}{\includegraphics[height=3.0ex]{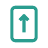}}}
\@namedef{ic@mag}{\raisebox{-0.8ex}{\includegraphics[height=3.0ex]{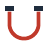}}}
\@namedef{ic@mr}{\raisebox{-0.8ex}{\includegraphics[height=3.0ex]{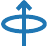}}}
\@namedef{ic@opt}{\raisebox{-0.8ex}{\includegraphics[height=3.0ex]{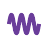}}}
\@namedef{ic@pair}{\raisebox{-0.8ex}{\includegraphics[height=3.0ex]{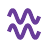}}}
\@namedef{ic@rad}{\raisebox{-0.8ex}{\includegraphics[height=3.0ex]{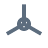}}}
\@namedef{ic@rp}{\raisebox{-0.8ex}{\includegraphics[height=3.0ex]{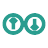}}}
\@namedef{ic@single}{\raisebox{-0.8ex}{\includegraphics[height=3.0ex]{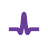}}}
\@namedef{ic@sqz}{\raisebox{-0.8ex}{\includegraphics[height=3.0ex]{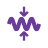}}}
\makeatother

\makeatletter
\let\prx@paragraph\paragraph
\renewcommand{\paragraph}{\par\addvspace{0.5\baselineskip}\prx@paragraph}
\makeatother
\begin{document}

\title{Sensing Life Beyond the Classical Limit:\\
       Quantum Biotechnology from Cell to Clinic}

\author{Issam A. Awad}
\affiliation{Department of Neurological Surgery, University of Chicago Medicine and Biological Sciences, Chicago, Illinois 60637, USA}

\author{Warwick P. Bowen}
\affiliation{School of Mathematics and Physics, The University of Queensland, St Lucia, Queensland 4072, Australia}
\affiliation{ARC Centre of Excellence in Quantum Biotechnology, The University of Queensland, St Lucia, Queensland 4072, Australia}

\author{Robijn F. Bruinsma}
\affiliation{Department of Physics and Astronomy, University of California, Los Angeles, California 90095, USA}
\affiliation{Department of Chemistry and Biochemistry, University of California, Los Angeles, California 90095, USA}

\author{Dominik B. Bucher}
\affiliation{TUM School of Natural Sciences, Department of Chemistry, Technical University of Munich, Lichtenbergstra{\ss}e 4, 85748 Garching, Germany}
\affiliation{Munich Center for Quantum Science and Technology (MCQST), Schellingstra{\ss}e 4, 80799 Munich, Germany}

\author{Lincoln D. Carr}
\email{lcarr@mines.edu}
\affiliation{Quantum Engineering Program and Department of Physics, Colorado School of Mines, Golden, Colorado 80401, USA}
\affiliation{Institute of Science and Technology Austria (ISTA), Am Campus 1, 3400 Klosterneuburg, Austria}

\author{Chia-Fu Chou}
\affiliation{Institute of Physics, Academia Sinica, Taipei 11529, Taiwan}
\affiliation{Research Center for Applied Sciences, Academia Sinica, Taipei 11529, Taiwan}

\author{Qiang Cui}
\affiliation{Departments of Chemistry, Physics, and Biomedical Engineering, Boston University, 590 Commonwealth Avenue, Boston, Massachusetts 02215, USA}

\author{Aaron P. Esser-Kahn}
\affiliation{Pritzker School of Molecular Engineering, University of Chicago, Chicago, Illinois 60637, USA}

\author{Randall H. Goldsmith}
\affiliation{Department of Chemistry, University of Wisconsin--Madison, Madison, Wisconsin 53706, USA}

\author{Oleg A. Igoshin}
\affiliation{Department of Bioengineering and Center for Theoretical Biological Physics, Rice University, Houston, Texas 77005, USA}

\author{Kunihiko Ishii}
\affiliation{Molecular Spectroscopy Laboratory, RIKEN, 2-1 Hirosawa, Wako, Saitama 351-0198, Japan}
\affiliation{Ultrafast Spectroscopy Research Team, RIKEN Center for Advanced Photonics, 2-1 Hirosawa, Wako, Saitama 351-0198, Japan}

\author{Nikhil Jayakumar}
\affiliation{Department of Physics and Technology, UiT The Arctic University of Norway, Klokkargårdsbakken 35, 9037 Troms{\o}, Norway}

\author{Pallav Kosuri}
\affiliation{Salk Institute for Biological Studies, 10010 North Torrey Pines Road, La Jolla, California 92037, USA}

\author{Sabrina R. Leslie}
\affiliation{Department of Physics and Astronomy, University of British Columbia, Vancouver, British Columbia V6T 1Z1, Canada}
\affiliation{Michael Smith Laboratories, University of British Columbia, Vancouver, British Columbia V6T 1Z4, Canada}

\author{Michael Levy}
\affiliation{Salk Institute for Biological Studies, 10010 North Torrey Pines Road, La Jolla, California 92037, USA}

\author{Peter C. Maurer}
\affiliation{Pritzker School of Molecular Engineering, University of Chicago, Chicago, Illinois 60637, USA}
\affiliation{Center for Molecular Engineering and Materials Science Division, Argonne National Laboratory, Lemont, Illinois 60439, USA}
\affiliation{Chan Zuckerberg Biohub Chicago, Chicago, Illinois 60642, USA}

\author{Alexander T. Pearson}
\affiliation{Department of Medicine, The University of Chicago, Chicago, Illinois 60637, USA}
\affiliation{Chan Zuckerberg Biohub Chicago, Chicago, Illinois 60642, USA}
\affiliation{Berggren Center for Quantum Biology and Medicine, University of Chicago, Chicago, Illinois 60637, USA}

\author{Martin B. Plenio}
\affiliation{Institut f\"ur Theoretische Physik and Center for Integrated Quantum Science and Technology (IQST), Universit\"at Ulm, Albert-Einstein-Allee 11, 89081 Ulm, Germany}

\author{Jennifer L. Ross}
\affiliation{Department of Physics, Syracuse University, Syracuse, New York 13244, USA}

\author{Joshua W. Shaevitz}
\affiliation{Joseph Henry Laboratories of Physics and Lewis-Sigler Institute for Integrative Genomics, Princeton University, Princeton, New Jersey 08544, USA}

\author{Julian Solway}
\affiliation{Berggren Center for Quantum Biology and Medicine, University of Chicago, Chicago, Illinois 60637, USA}
\affiliation{Section of Pulmonary and Critical Care Medicine, Department of Medicine, The University of Chicago, Chicago, Illinois 60637, USA}

\author{Allison H. Squires}
\affiliation{Pritzker School of Molecular Engineering, University of Chicago, Chicago, Illinois 60637, USA}
\affiliation{Institute for Biophysical Dynamics, University of Chicago, Chicago, Illinois 60637, USA}

\author{Julia R. Widom}
\affiliation{Department of Chemistry and Biochemistry and Oregon Center for Optical, Molecular and Quantum Science, University of Oregon, Eugene, Oregon 97403, USA}

\author{Wesley P. Wong}
\affiliation{Department of Pediatrics, Harvard Medical School, Boston, Massachusetts 02115, USA}
\affiliation{Department of Biological Chemistry and Molecular Pharmacology, Blavatnik Institute, Harvard Medical School, Boston, Massachusetts 02115, USA}
\affiliation{Program in Cellular and Molecular Medicine, Boston Children's Hospital, Boston, Massachusetts 02115, USA}
\affiliation{Wyss Institute for Biologically Inspired Engineering, Harvard University, Boston, Massachusetts 02115, USA}

\date{\today\newpage}

\begin{abstract}
Quantum sensing now operates in living systems. Quantum magnetometers record brain activity in the clinic, and hyperpolarized magnetic resonance imaging (MRI) maps tumor metabolism in patients. Within the past two years, a genetically encoded spin qubit
has been driven coherently in cooled human cells, and radio waves have driven radical-pair spin dynamics in living bacteria and a living animal. We assess 27 quantum biotechnologies, from clinical magnetometers and hyperpolarized MRI to probes inside living cells and entangled light. For each we state the quantum resource it uses, what it
adds beyond the best available method, the scale it reaches today, and its main limitation. Classical biophysics moved from ensembles in tissue to single molecules in cells a generation ago. The genetically encoded probes demonstrated so far are read as averages over many copies. A single copy, read alone, would report the magnetic field, nuclear spins, and radicals within a few nanometers of one protein in a living cell. Radio waves can shift radical-pair yields in a protein. Switching them on and off while recording a cellular response, such as gene expression, would show whether spin coherence in a protein can control that response. We sort proposed quantum effects in biology by the strength of their evidence, from established to speculative, and treat living matter as a laboratory for open quantum systems. We set milestones from laboratory demonstration to clinical use over the next twenty years, and pose 32 open problems in neuroscience, metabolism, pathological processes and treatment, cell and molecular biophysics, measurement and control of biomolecules, quantum biology, and open quantum systems in living matter.
\end{abstract}

\maketitle
\onecolumngrid\clearpage\twocolumngrid

\section{Introduction}
\label{sec:intro}

A magnetometer helmet records brain activity in a freely moving
person~\cite{boto2018moving} and epileptic discharges in a child~\cite{feys2022onscalp},
without cryogenics.
A hyperpolarized tracer follows a tumor's metabolism in a patient, in real time, by
magnetic resonance imaging (MRI)~\cite{nelson2013metabolic}. A protein that a cell expresses works as a spin qubit~\cite{feder2025fluorescent}. Radio waves address radical-pair spin states inside living cells and animals~\cite{abrahams2026quantum,burd2026magnetic}.
Together they make up \textit{quantum biotechnology}, a field whose literature is scattered across physics, chemistry, biology, and medicine. This Roadmap gathers that literature in one place.

\textit{What makes a measurement of living matter quantum, and what does its quantum nature add beyond the best available method?} We call the first answer the \textit{quantum resource} of a
measurement. It may be quantized energy levels alone (Q0), as in fluorescence~\cite{lichtman2005fluorescence} or a positron emission tomography (PET) scan~\cite{phelps2000positron}, or the phase of a superposition (Q1), as in MRI~\cite{lauterbur1973image}, or entanglement and other nonclassical states (Q2), as in a squeezed-light microscope~\cite{casacio2021quantum}. A coherent superposition of a single particle is already nonclassical. Entanglement and squeezing involve more than one particle, spatially separated particles for entanglement and many photons for a squeezed state. We call the second answer its \textit{quantum utility}. A quantum measurement can open a second channel on the same target, so that a clinician reads both (Complementary). It can record the same
quantity more precisely at the same cost to the sample (Advantaged)~\cite{casacio2021quantum}. Or it
can obtain information that no other method obtains under stated constraints (Privileged)~\cite{simmons2024hyperpolarized}. In hyperpolarized $^{13}$C MRI, dynamic nuclear polarization raises the signal of injected pyruvate more than 10{,}000-fold, so the scanner follows its conversion to lactate in a patient's tumor~\cite{nelson2013metabolic}. PET with fluorodeoxyglucose measures only glucose uptake. The resource of hyperpolarized MRI is the precession phase of a nuclear spin (Q1), and its utility is Complementary to PET. A measurement in a living system also differs in how many quantum objects it reads out, how it reads them, and how fast. Sections~\ref{sec:qhierarchy} and~\ref{sec:cap} define resource and utility, and Sec.~\ref{sec:further} takes up number, readout, and time.

\textit{What can be measured in living systems that could not be measured before?} Protein complexes, ribosomes, synaptic vesicles, and the machinery between them are 10 to 100\,nm across and move on microsecond to second
timescales through crowded surroundings. To record their dynamics, an instrument has to resolve that scale, in a living cell at warm temperatures, in real time, through that crowd.
Cryo-electron microscopy resolves that length scale, but not in a living cell. Fluorescence microscopy works in
the living cell~\cite{lichtman2005fluorescence}, and tracks single labeled molecules to within a few nanometers, one at a time~\cite{yildiz2003myosin,deguchi2023direct,scheiderer2025minflux}. The rest of the classical toolkit splits the same
way, as we review in Section~\ref{sec:classical}. Spin-based quantum sensors are the first candidates for
the whole job, because spin coherence and nuclear polarization last orders of magnitude longer than electronic coherence, and in some molecules, such as pyruvate, a hyperpolarized $^{13}$C nucleus in solution stays polarized for about a minute~\cite{ardenkjaerlarsen2003increase,deh2024first}, long enough to follow a fast metabolic step, such as the conversion of pyruvate to lactate. The lifetime depends very much on the molecule that carries the nucleus. Feder \textit{et al.} turned enhanced yellow fluorescent protein, which cells express, into a spin qubit. Light places the protein in a metastable triplet state and polarizes its spin, microwaves drive the spin, and delayed fluorescence reads it out. They drove the spin coherently in human cells at 175\,K and detected it by optically detected magnetic resonance in bacteria at room temperature~\cite{feder2025fluorescent}. Read at a named protein, such a probe would report the spins and fields within a few nanometers of that protein. No other method available today detects them, so the measurement would be Privileged. Every demonstration so far averages over many proteins. Section~\ref{sec:platforms} reviews the methods one at a time, from optically pumped magnetometers (OPMs) through diamond and protein spin
qubits to entangled
light. Table~\ref{tab:census} gives each its resource and utility, and Table~\ref{tab:roadmap} its present scale and limits. The tables cover all 27 methods, from clinical instruments to probes inside cells and quantum light.

\textit{Does biology itself use quantum mechanics, beyond the bonding and structure of its molecules, in tunneling, coherence, or other quantum effects that change the rate of a biological reaction?} Enzymes transfer hydrogen with kinetic isotope effects far above the semiclassical limit~\cite{klinman2013hydrogen},
and proton tunneling in those reactions is now undisputed~\cite{masgrau2006atomic}. Electrons also tunnel between protein redox centers~\cite{gray2005long}, although they can travel a long distance without long-lived electronic coherence. Photosynthetic complexes deliver excitation energy
with near-unit quantum yield, and their spectra show vibronic coherence, but no experiment has tied that coherence to the yield~\cite{cao2020quantum}. Cryptochrome radical pairs respond to a magnetic field \textit{in vitro}~\cite{maeda2012magnetically},
including the cryptochrome of a migratory songbird~\cite{xu2021magnetic}, but no experiment has shown that a bird's cryptochrome responds at the strength of the Earth's field in a living animal~\cite{hore2016radical}. Chirality-induced spin selectivity (CISS), in which chiral structures couple the momentum of an electron to its spin, has been observed in physics laboratories~\cite{naaman2022chiral}, but it has not been established whether nature makes use of this process, for example to establish or require homochirality in biology. Nuclear spins that carry information in the brain
remain a proposal~\cite{fisher2015quantum}. Section~\ref{sec:qbiology} treats each of these effects as a sensing target. Several of the contested effects can be settled only by a measurement inside a living system at the scale of one enzyme or one photoreceptor. A cell is an open quantum system whose surroundings, its bath, cannot be engineered away. Given that noise is unavoidable, it is likely to have been made use of in quantum biological phenomena: theoretical models of photosynthesis (vibrational noise), magnetoreception (nuclear spin noise), and olfaction (vibrational noise) all require an intermediate amount of noise to operate optimally~\cite{huelga2013vibrations}, and CISS is absent unless the system is open in some way~\cite{VittmannKL22}. The correlated noise of that bath causes decoherence but also carries biological information, so cells are a place to investigate new open-system physics~\cite{lacroix2026tensor,keeling2026process}.

\textit{What must quantum methods demonstrate before clinicians and cell biologists adopt them, and which clinical decisions and biological questions will they then impact?} In the clinic, a magnetometer or hyperpolarized scan has to change a diagnosis or a treatment decision in a clinical trial. Magnetoencephalography already has cleared devices~\cite{fda2024triux}. Hyperpolarized $^{13}$C MRI is in patient trials~\cite{nelson2013metabolic}, with dozens of polarizers installed by GE Healthcare, Polarize, and NVision Quantum Technologies. Parahydrogen-polarized MRI is already at the level of mouse studies, and clinical trials will commence soon~\cite{blanchard2026quantum}. Genetically encoded sensors and engineered spin chemistry lack a cleared device for comparison. In either case, validating a biomarker takes years, and so does turning a laboratory demonstration into a prototype and then a clinical product. In microscopy, squeezed or entangled light has to beat the best classical microscope at the same light dose in scattering tissue as well as in cell monolayers. Inside the cell, the next goal is an ensemble of genetically encoded reporters that reads a chosen event, such as a phosphorylation, at a chosen site, first in cultured cells and then, with a readout that works through tissue, in an organ. Reading the spin of one protein molecule without averaging over its neighbors needs a per-molecule sensitivity more than two orders of magnitude beyond today's, and could come within five to ten years if that gain is made (Sec.~\ref{sec:roadmap}). Single-molecule biophysics made this transition in the 1990s, when averaging over tissue gave way to watching one motor protein step~\cite{neuman2004optical}. Radio-frequency (RF) or microwave fields could go further and drive the spin dynamics of a protein, changing the products of its reaction and the cell's response (Sec.~\ref{sec:qcontrol}). Such control would let an experiment test whether an enzyme, a photoreceptor, a magnetoreceptor, or a neuron uses quantum mechanics.
Section~\ref{sec:openproblems} poses open problems in neuroscience, in metabolism, in pathology and treatment, in cell and molecular biophysics, and in the measurement and control of biomolecules, on whether biology uses quantum mechanics, and on open quantum systems in living matter. Section~\ref{sec:translation} lays out the pathway to the
clinic and its precedents, and Sec.~\ref{sec:roadmap} sets milestones over one to twenty
years, from expanded clinical trials to quantum control of cellular processes.
Section~\ref{sec:collaboration} proposes shared resources and reporting standards for
claims of quantum advantage. Finally, in Sec.~\ref{sec:conclusions} we conclude.

Of the relevant reviews that precede this one, Mauranyapin \textit{et al.} surveyed the prospects
of quantum biotechnology for the non-specialist~\cite{mauranyapin2022quantum}, Aslam \textit{et al.} assessed optically pumped magnetometers and nitrogen-vacancy (NV) centers in diamond for clinical use~\cite{aslam2023quantum}, and Gassab \textit{et al.} mapped the evidence for quantum effects in biology~\cite{gassab2026quantum}. Wu \textit{et al.} reviewed diamond quantum devices in biology~\cite{wu2016diamond}. The first two were written before a quantum probe had
been expressed by a living cell or addressed by radio waves in a living animal, and the
third describes itself as a narrative evidence map. Here we put a clinical MRI scanner and a spin qubit expressed in a cell on the same footing, judged by their quantum resource and their quantum utility. We treat the engineered protein as a probe for biology rather than as a host for a qubit. This Roadmap covers quantum sensors from the clinic, where they have worked for decades, to the inside of a living cell. We wrote it for biophysicists deciding whether to bring a quantum probe into their own laboratories.

\section{Aspects of a Quantum Measurement}
\label{sec:framework}

Consider single-molecule biophysics. We place one fluorescent molecule under a microscope. If we fit the centroid of its image, we locate it to tens of nanometers, and to about a nanometer with enough photons and in good imaging conditions~\cite{schmidt1996imaging,yildiz2003myosin}. The molecule absorbs and emits at discrete frequencies because its energy levels are quantized. Even a classical system, however, could take up energy from a drive and lose it to its environment as light. We also do not need a quantum theory of light to fit the image, since a classical wave falling on a detector that absorbs in discrete quanta produces the same detector counts. If instead we
record when each photon arrives and count how often two arrive together, we find fewer
coincidences than any classical wave allows, because a single emitter cannot emit two photons
at once. The size of that shortfall tells us how many molecules are localized in the detection
spot~\cite{ta2010extended}. A microscope built on the coincidences themselves resolves detail
that the ordinary image blurs~\cite{tenne2019super}. The molecule and its photons stay the same throughout, and only the coincidence measurements need the quantum theory of light.

The measurements also differ in how many molecules they read, how they read them, and how long they take. If a thousand molecules share the spot, the centroid fit returns their average position, and the shortfall in coincidences falls to one part in a thousand. The fit uses an intensity image built from a millisecond of light, and the coincidence count needs the arrival times of individual photons collected over minutes.

\subsection{Quantum Resource}
\label{sec:qhierarchy}

The quantum resource of a measurement is the part of quantum mechanics needed to predict its outcome.
Following Degen, Reinhard, and Cappellaro~\cite{degen2017quantum}, we distinguish three quantum resources.

\begin{figure*}[t]
\centering
\includegraphics[width=\textwidth]{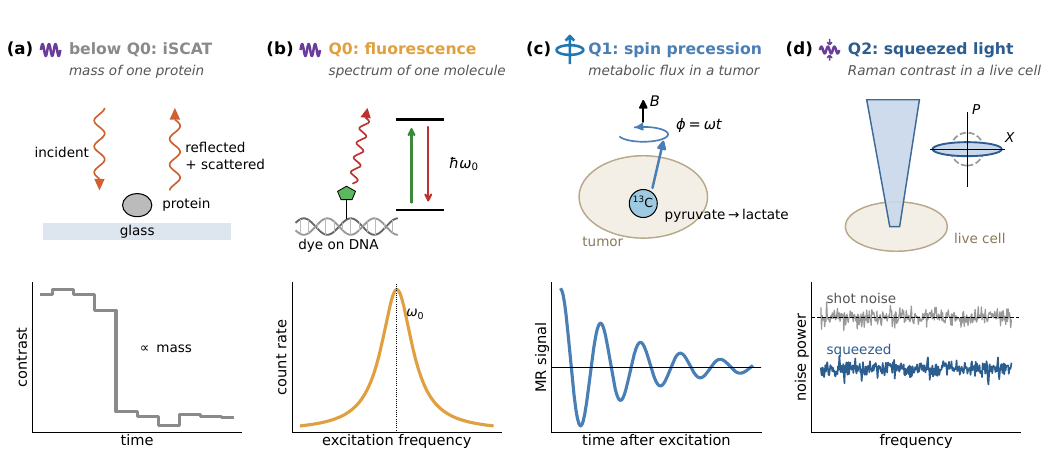}
\caption{One measurement at each level of quantum resource, from classical (below Q0) to Q2 (Sec.~\ref{sec:qhierarchy}). (a) In a classical measurement, light scattered by a protein interferes with light reflected at the glass, and the iSCAT contrast steps when a protein lands, in proportion to its mass. (b) A dye on a DNA molecule (Q0) fluoresces most brightly when the excitation matches its transition frequency $\omega_0$. (c) In hyperpolarized $^{13}$C MRI of a tumor (Q1), the $^{13}$C nuclear spin of injected pyruvate precesses about the field $B$ and accumulates the phase $\phi=\omega t$, which the scanner records as a decaying oscillation. (d) Squeezed light focused into a live cell (Q2), as in stimulated Raman microscopy, has less noise in one quadrature than shot noise, the lower limit for classical light.  Glyphs match those used in Figs.~\ref{fig:landscape} and~\ref{fig:roadmap}.}
\label{fig:resources}
\end{figure*}

We use Quantum 0.0 (Q0) for measurements that exploit quantized energies or quantum transition rates without relying on a relative phase to form the signal. Conventional PET is an example. A radioactive tracer emits positrons, and the scanner detects pairs of annihilation photons in coincidence. Their detection locations allow a classical algorithm to reconstruct the tracer activity distribution. Single-photon emission computed tomography (SPECT), photon-counting computed tomography (CT)~\cite{rajendran2022first}, and fluorescence and absorption spectra, like the line spectrum of an atom, are also Q0. This is the physics introduced by Planck, Einstein, and Bohr. A measurement is Q0 when its outcome depends on the frequency, strength, or rate of a transition between quantized levels of the target, a tracer, or the probe, whether it counts the quanta emitted or records the light absorbed. It is classical, which we call below Q0, when it depends only on the sample's non-resonant response to a classical field, its refractive index, polarizability, or mechanical compliance, as in phase contrast, interferometric scattering (iSCAT) microscopy, and optical tweezers. A measurement is classed by the highest resource needed to predict its outcome, whatever physics its components use. A
photodiode works by its band gap and a transistor by Fermi--Dirac statistics, but an
image formed with classical light on either of them is a classical measurement, and the
baselines of Sec.~\ref{sec:classical} that read only such a response are classical, even though the
shot noise that limits them has a quantum origin.

With the second resource, Quantum 1.0 (Q1), the outcome depends on the phase of a superposition,
which is to say on coherence. Nuclear magnetic resonance (NMR) is the most familiar case, and its imaging form, MRI, reads the
precession phase of a thermal spin ensemble. An NV center in diamond senses a magnetic field through the phase its spin superposition accumulates. The formalism is that of Heisenberg and Schr\"odinger, and NMR followed about twenty years later, in 1946.

With the third resource, Quantum 2.0 (Q2), the outcome depends on entanglement, on squeezing, or on some other
state of the field or of the spins that no classical description can reproduce. A
squeezed-light microscope pushes the vacuum fluctuations that set the shot-noise floor
below their usual value~\cite{casacio2021quantum}. An entangled pair of photons carries correlations that a
heralded~\cite{morris2015imaging} or undetected-photon~\cite{kviatkovsky2020microscopy}
microscope turns into an image. The antibunched light of the opening example is Q2, because its coincidence rate falls below a bound that every classical field obeys~\cite{kimble1977photon}. Bell tests and entangled sensors that beat the standard quantum limit also rest on violations of classical bounds, although no Bell test has yet been applied to biomedical imaging. Figure~\ref{fig:resources} shows an example of each resource beside a classical measurement. Its Q2 example is squeezed light, and entangled and antibunched light are the other photon-based Q2 resources.

The same hardware can make measurements that need different resources.  Superconducting Josephson circuits give one example of each resource, a photon counter at Q0, a magnetometer at Q1, and a quantum processor at Q2. The photon counter registers the microwave photons that spins in a sample emit as they relax~\cite{albertinale2021detecting}. In the superconducting quantum interference device (SQUID) magnetometer, magnetic flux through a loop of two junctions shifts the phase of the superconducting wavefunction and so changes the voltage across the loop~\cite{cohen1972magnetoencephalography,degen2017quantum}. The processor, a transmon, has run a Grover search~\cite{grover1997quantum} over the photon-number states of a microwave cavity to find an unknown signal frequency~\cite{xu2026experimental}, and Allen \textit{et al.} showed that such a search needs quadratically fewer interrogations than a frequency sweep~\cite{allen2025quantum}.

\subsection{Quantum Utility}
\label{sec:cap}

Quantum utility rates a quantum measurement against the best available method for the same task, as Complementary, Advantaged, or Privileged.  One platform can have different utilities in different applications.

A measurement is \textit{Complementary} [C] when another method measures a different quantity on the same target and the two readings are used together. To locate an epileptic focus, OPM magnetoencephalography (MEG) records the magnetic field of a neural current~\cite{boto2018moving,feys2022onscalp} and scalp electroencephalography (EEG) records its electric potential.  MEG detects currents tangential to the skull well and radial currents hardly at all, because a radial current produces almost no field outside the head. EEG detects both orientations but localizes them less sharply, so the two are recorded together. To assess how aggressive a prostate tumor is, hyperpolarized $^{13}$C MRI follows the conversion of pyruvate to lactate in the patient within a minute~\cite{nelson2013metabolic}, and mass spectrometry of the biopsy taken afterward reports the metabolite pools. The flux appears only in the first reading and the pools only in the second.

A measurement is \textit{Advantaged} [A] when it measures the same quantity as another method with smaller uncertainty at the same cost to the sample. The cost depends on the channel, the physical carrier of the signal, which may be magnetic, magnetic-resonance, spin, optical, or radiological. For light it is the photon dose, because a living sample tolerates only so much light
before it is damaged~\cite{mauranyapin2022quantum}. For magnetic and
magnetic-resonance methods it is the measurement time at a stated
field~\cite{degen2017quantum}, and for the radiological methods it is the radiation
dose~\cite{rajendran2022first}. Casacio
\textit{et al.} built a stimulated Raman microscope with squeezed light and improved the
signal-to-noise ratio (SNR) by 35\% over the best classical performance at
photodamage-limited illumination~\cite{casacio2021quantum}. Entangled probes reduce the
phase uncertainty $\delta\phi$ from the standard quantum limit $\delta\phi \sim
1/\sqrt{n}$ toward the Heisenberg limit $\delta\phi \sim 1/n$, where $n$ is the number
of probes, though loss confines practical states to $n=2$--$5$~\cite{mauranyapin2022quantum}.
Hyperpolarization raises the $^{13}$C magnetic-resonance signal by more than four orders
of magnitude over thermal polarization at the same
field~\cite{ardenkjaerlarsen2003increase}. Both readings are taken at the same field and measurement time, so the gain comes at equal cost.

A measurement is \textit{Privileged} [P] when it is the only way to obtain its result under stated constraints. Constraints may restrict the sample, such as a living cell, and the reading, such as a spatial scale or a time resolution. Limits on dose or apparatus count as costs, defined above for each channel. Utility is stated relative to the methods available now, so an entry can move from Privileged to Advantaged or Complementary as other methods improve. Inside a living cell, for example, the constraints are a spatial resolution of 10--100\,nm, resolved dynamics, and dense surroundings, all at once~\cite{aslam2023quantum}. The protein spin qubit of Sec.~\ref{sec:intro}, read by optically detected magnetic resonance (ODMR)~\cite{feder2025fluorescent}, is a candidate, as is a functionalized nanodiamond, though a nanodiamond is larger than a protein and harder to attach at a chosen site. Because no other method senses the magnetic field, nuclear spins, and radicals at a chosen protein under these constraints, such a measurement would be Privileged.
A proposed utility is one that no measurement under the stated constraints has yet shown. Table~\ref{tab:census} sets proposed utilities in italics. 

Some of the methods a quantum measurement is compared with are themselves quantum devices. In brain measurement, fluorodeoxyglucose positron emission tomography (FDG-PET)~\cite{phelps2000positron} is Q0, and SQUID magnetoencephalography~\cite{cohen1972magnetoencephalography}, functional MRI (fMRI), and OPM-MEG~\cite{boto2018moving} are Q1.  PET, SPECT, NMR, MRI, and SQUID magnetometry have served medicine for decades, and this Roadmap treats them as quantum baselines for new methods.

\begin{figure}[t]
\centering
\includegraphics[width=\columnwidth]{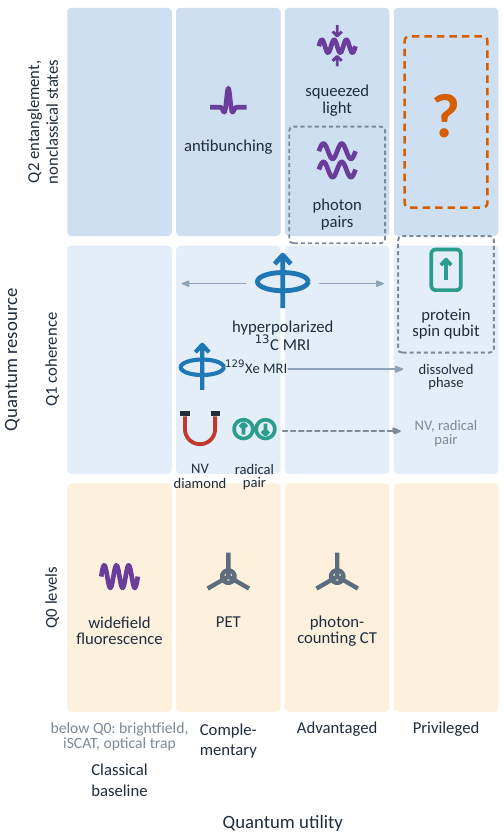}
\caption{The quantum resource of a sensing method does not determine its utility. A
method with more than one utility is drawn once, with an arrow. Dashed outlines and arrows mark proposed utilities (italic in Table~\ref{tab:census}). All entries are in Table~\ref{tab:census}.}
\label{fig:landscape}
\end{figure}

Figure~\ref{fig:landscape} places a few methods on the two classifications at once. Each method is drawn as a glyph: a magnet for magnetometry, a precessing spin for magnetic resonance, a barrel holding a spin for the protein spin qubit, a spin pair for the radical pair, rays for the radiological methods, a wave for classical light, a single blip for a single photon, a wave pressed by arrows for squeezed light, and two waves for entangled photons. Glyphs match those used in Fig.~\ref{fig:roadmap} and Tables~\ref{tab:census} and~\ref{tab:roadmap}.

MRI and NV diamond both use coherence (Q1). Against thermal MRI, hyperpolarized MRI is Advantaged in signal at equal field and time. In the clinic the two are Complementary, since thermal MRI images anatomy and hyperpolarized MRI images metabolism. An NV center at a chosen protein inside a cell is a candidate for Privileged. One resource, coherence, thus supports all three utilities.

Squeezed and entangled light have so far only sharpened measurements that classical methods already make. Casacio \textit{et al.} call their squeezed-light Raman microscope an ``absolute quantum advantage,'' because photodamage stops a classical microscope from reaching the same signal-to-noise ratio~\cite{casacio2021quantum}. At the same dose, a classical microscope measures the same Raman contrast with a larger variance, so we class the microscope Advantaged. Theorems show that for a phase read through a lossy sample, or a field read by spins that dephase independently and without memory, entangled probes improve on the standard quantum limit by at most a constant factor at large $n$~\cite{huelga1997improvement,escher2011general,demkowicz2012elusive}; with noise that has memory the improvement can grow with $n$~\cite{chin2012quantum}. A constant-factor gain at equal cost is Advantaged. A Q2 measurement would be Privileged if it estimated a nonclassical correlation inside the target, which no other method reaches, with the target acting as its own probe (Sec.~\ref{sec:probetarget}). No such measurement has yet been made, so the Q2 Privileged box of Fig.~\ref{fig:landscape} is empty.

\subsection{Probe and Target}
\label{sec:probetarget}

Every measurement in this Roadmap has a probe, the system whose state the instrument reads, and a target, the system or process under study. Resource and utility classify the measurement by its probe, whatever the target. A fluorescent protein and a cryptochrome each hold an electron spin that can be driven coherently (Secs.~\ref{sec:proteinqubits} and~\ref{sec:radicalpairs}), so as probes they are classed alike. The fluorescent protein is engineered, and the cell expresses it to report on its surroundings. If the radical-pair hypothesis is right, a migrating bird uses the cryptochrome to sense the Earth's field~\cite{hore2016radical}. The two differ in their targets. When an instrument reads the cryptochrome's own spin, or the spin a neuron is using~\cite{fisher2015quantum}, probe and target coincide.

\subsection{Number, Readout, and Time}
\label{sec:further}

Whether a quantum measurement suits a task also depends on how many quantum objects it reads, how its signal is read out, and how long a reading takes. For a coherent probe, one reading has to end within the coherence time (Sec.~\ref{sec:platforms}). Tables~\ref{tab:census} and~\ref{tab:roadmap} list these beside resource and utility.

Consider as a concrete example a brain-computer interface. One kind turns attempted speech into a synthesized voice. To sound natural, it has to read the motor cortex and produce sound within about 25\,ms, close to the delay with which speakers hear their own voice~\cite{wairagkar2025instantaneous}. Implanted arrays of 256 electrodes read the spikes of hundreds of neurons, one spike at a time, and are the classical baseline~\cite{hochberg2006neuronal,wairagkar2025instantaneous}. An OPM helmet works without surgery.
Each sensor averages the precession of some $10^{12}$ rubidium atoms but completes that average within a few milliseconds. A speller built on the helmet identified which of nine targets the user attended to with 97.7\% average accuracy in three users, but each decision took a 2\,s trial~\cite{wittevrongel2021practical}, eighty times the delay a voice interface allows. A monolayer of MoS$_2$ reports the voltage across it as a change in photoluminescence, label-free and within a millisecond, so far beneath cultured cardiomyocytes. Its sensitivity, however, is 39 to 59\,$\mu$V/$\sqrt{\mathrm{Hz}}$, against less than 0.1\,$\mu$V/$\sqrt{\mathrm{Hz}}$ for an electrode array~\cite{ren2025trionic}, so the monolayer is fast enough but not sensitive enough. A diamond held beside an excised axon reads a single action potential with an NV ensemble at a signal-to-noise ratio near one, too low for an interface that must act on every spike. Through the body of a live worm, just over a millimeter away, it records the average of many spikes~\cite{barry2016optical}. A single NV center needs about a quarter of a second of averaging to resolve a 1\,nT oscillating field in bulk diamond~\cite{zhao2023subnanotesla}, and about three days in a 30\,nm nanocrystal of the kind delivered into a cell~\cite{maze2008nanoscale,balasubramanian2008nanoscale}. A spike lasts a millisecond. The electrode array serves as the interface
because its reading fits inside the loop time, and the diamond and the single NV center do not. Outside the loop, the NV reading gives the size and direction of the axial current, which electrodes infer only indirectly, so in a neuroscience experiment it is Complementary to electrode recording.

\begin{table*}[t]
\caption{The 27 quantum sensing methods of this Roadmap and the seven classical baselines (first seven rows) they are compared with, placed by quantum resource $Q$ and utility, with $N$ the number of quantum objects read (Sec.~\ref{sec:further}). Symbols as in Fig.~\ref{fig:landscape}. C, A, and P mark Complementary, Advantaged, and Privileged utility (Sec.~\ref{sec:cap}). Italic marks a proposed (not yet demonstrated) or estimated value. DIC, differential interference contrast; iSCAT, interferometric scattering; MINFLUX, minimal photon flux; smFRET, single-molecule F\"orster resonance energy transfer; PET, positron emission tomography; SPECT, single-photon emission computed tomography; NMR, nuclear magnetic resonance; SQUID, superconducting quantum interference device; MEG, magnetoencephalography; OPM, optically pumped magnetometer; ZULF, zero- to ultralow-field; NV, nitrogen-vacancy; Q-ISM, quantum image scanning microscopy; ETPA, entangled two-photon absorption; QOCT, quantum optical coherence tomography.}
\label{tab:census}
\begin{ruledtabular}
\footnotesize\setlength{\tabcolsep}{4pt}
\begin{tabular}{IL{1.74in}L{0.30in}L{0.66in}L{0.82in}L{1.68in}L{0.60in}}
 & Method & $Q$ & $N$ & Utility & Task & Ref.\\
\hline
\rowcolor{bandbase}\ic{opt} & Brightfield, DIC & -- & -- & -- & morphology & --\\
\rowcolor{bandbase}\ic{opt} & iSCAT, mass photometry & -- & -- & -- & mass of one protein & \cite{piliarik2014direct,young2018quantitative,ginsberg2025interferometric}\\
\rowcolor{bandbase}\ic{opt} & Widefield fluorescence & $Q0$ & \prop{$10^{3}$} & -- & labeled structure & \cite{lichtman2005fluorescence}\\
\rowcolor{bandbase}\ic{opt} & Single-molecule localization (incl.\ MINFLUX) & $Q0$ & \prop{$1$} & -- & molecule position & \cite{betzig2006imaging,scheiderer2025minflux}\\
\rowcolor{bandbase}\ic{opt} & smFRET & $Q0$ & \prop{2} & -- & nm-scale distance & \cite{roy2008practical,agam2023reliability}\\
\rowcolor{bandbase}\ic{opt} & Convex lens-induced confinement (CLiC) & $Q0$ & \prop{1--10} & -- & single molecules held in view & \cite{leslie2010convex}\\
\rowcolor{bandbase}\ic{opt} & Optical tweezers & -- & -- & -- & force and extension & \cite{neuman2004optical,halvorsen2026beyond}\\
\rowcolor{bandq0}\ic{rad} & PET / SPECT & $Q0$ & \prop{$10^{2}$--$10^{4}$} & \textbf{C} & tracer distribution & \cite{phelps2000positron}\\
\rowcolor{bandq0}\ic{rad} & Photon-counting CT & $Q0$ & \prop{$10^{6}$} & \textbf{A} & dose and spectral CT & \cite{rajendran2022first}\\
\rowcolor{bandq0}\ic{opt} & Trionic MoS$_2$ voltage imaging & $Q0$ & \prop{$10^{5}$} & \prop{\textbf{C}} & \prop{label-free voltage} & \cite{ren2025trionic}\\
\rowcolor{bandq0}\ic{opt} & Comb breath analysis & $Q0$ & \prop{$10^{14}$--$10^{16}$} & \prop{\textbf{C}} & \prop{multiplexed species} & \cite{thorpe2008cavity}\\
\rowcolor{bandq1}\ic{mr} & NMR / MRI & $Q1$ & \prop{$10^{13}$--$10^{15}$} & \textbf{C} & structure and contrast & \cite{lauterbur1973image}\\
\rowcolor{bandq1}\ic{mag} & SQUID-MEG & $Q1$ & -- & \textbf{C} & current source & \cite{cohen1972magnetoencephalography}\\
\rowcolor{bandq1}\ic{mag} & OPMs & $Q1$ & \prop{$10^{12}$} & \textbf{C}--\textbf{A} & magnetic field & \cite{boto2018moving,feys2022onscalp}\\
\rowcolor{bandq1}\ic{mr} & Hyperpolarized $^{13}$C MRI & $Q1$ & \prop{$10^{16}$} & \textbf{C}--\textbf{A} & metabolic flux; pH; temperature & \cite{nelson2013metabolic,trofimov2026selective,gottwald2025temperature}\\
\rowcolor{bandq1}\ic{mr} & Hyperpolarized NMR spect. & $Q1$ & \prop{$10^{18}$} & \prop{\textbf{C}--\textbf{A}} & \prop{signal gain in solution} & \cite{ardenkjaerlarsen2003increase}\\
\rowcolor{bandq1}\ic{mr} & $^{129}$Xe MRI & $Q1$ & \prop{$10^{17}$} & \textbf{C}--\textbf{P} & ventilation; gas exchange & \cite{mugler1997mr,niedbalski2021protocols,fda2022xenoview}\\
\rowcolor{bandq1}\ic{mr} & $^{23}$Na MRI & $Q1$ & \prop{$10^{9}$--$10^{12}$} & \prop{\textbf{C}} & direct neural activity & \cite{yu2026neuronal,yu2026high}\\
\rowcolor{bandq1}\ic{mr} & ZULF-NMR & $Q1$ & \prop{$10^{15}$} & \prop{\textbf{C}} & \prop{$J$-spectra} & \cite{put2021zero}\\
\rowcolor{bandq1}\ic{rp} & Engineered radical pairs & $Q1$ & \prop{$10^{6}\!\to\!1$} & \textbf{C}--\prop{\textbf{P}} & spin readout and control & \cite{abrahams2026quantum,burd2026magnetic,meng2026optically}\\
\rowcolor{bandq1}\ic{mag} & NV diamond & $Q1$ & $1$ & \textbf{C}--\prop{\textbf{P}} & field, temperature, spin & \cite{mcguinness2011quantum,kucsko2013nanometre,barry2016optical,aslam2023quantum}\\
\rowcolor{bandq1}\ic{hex} & Protein spin qubits & $Q1$ & \prop{$10^{9}\!\to\!1$} & \prop{\textbf{P}} & \prop{spin at a named protein} & \cite{feder2025fluorescent}\\
\rowcolor{bandq2}\ic{single} & Antibunching counting & $Q2$ & \prop{1--10} & \textbf{C} & molecule number & \cite{weston2002measuring,ta2010extended}\\
\rowcolor{bandq2}\ic{sqz} & Squeezed-light microscopy & $Q2$ & \prop{$10^{15}$} & \textbf{A} & Raman contrast at fixed dose & \cite{casacio2021quantum}\\
\rowcolor{bandq2}\ic{sqz} & Squeezed-light particle tracking & $Q2$ & \prop{$10^{8}$} & \textbf{A} & microrheology in live yeast & \cite{taylor2013biological}\\
\rowcolor{bandq2}\ic{sqz} & Squeezed-light spectroscopy & $Q2$ & \prop{$10^{6}$} & \prop{\textbf{A}} & \prop{atomic absorption spectroscopy} & \cite{polzik1992spectroscopy}\\
\rowcolor{bandq2}\ic{pair} & Imaging with undetected photons & $Q2$ & \prop{$10^{4}$} & \prop{\textbf{A}} & infrared contrast at low flux & \cite{kviatkovsky2020microscopy,pearce2023practical,ma2023eliminating,kornienko2026widefield,shapiro2015classical}\\
\rowcolor{bandq2}\ic{pair} & NOON imaging & $Q2$ & \prop{2--3} & \prop{\textbf{A}} & \prop{phase sensitivity} & \cite{israel2014supersensitive}\\
\rowcolor{bandq2}\ic{mag} & Entangled magnetometry & $Q2$ & \prop{$10^{6}$} & \prop{\textbf{A}} & \prop{field sensitivity} & \cite{sewell2012magnetic}\\
\rowcolor{bandq2}\ic{pair} & Heralded-photon imaging & $Q2$ & \prop{2} & \prop{\textbf{A}} & low-flux imaging & \cite{morris2015imaging}\\
\rowcolor{bandq2}\ic{pair} & Q-ISM & $Q2$ & \prop{2} & \prop{\textbf{A}} & \prop{super-resolution} & \cite{tenne2019super}\\
\rowcolor{bandq2}\ic{pair} & ETPA & $Q2$ & \prop{2} & \prop{\textbf{A}} & \prop{two-photon absorption} & \cite{parzuchowski2021setting}\\
\rowcolor{bandq2}\ic{pair} & QOCT & $Q2$ & \prop{2} & \prop{\textbf{C}} & \prop{dispersion-canceled depth} & \cite{nasr2009quantum}\\
\rowcolor{bandq2}\ic{pair} & Entangled birefringence imaging & $Q2$ & \prop{2} & \prop{\textbf{A}} & \prop{polarization contrast} & \cite{zhang2024quantum}\\
\end{tabular}
\end{ruledtabular}
\end{table*}

\begin{table*}[t]
\caption{The quantum sensing methods of Table~\ref{tab:census} as they stand today. Columns are defined in Sec.~\ref{sec:further}. Averaged means an ensemble or repetition average; single shot means one projective reading. Status: clinical (approved, or in patient trials where marked), \textit{in vivo} (living animal), in cells, \textit{in vitro} (biological material, not living), laboratory (no biological sample). Italic
marks a proposed value. $T_2^{\mathrm{CPMG}}$ is the coherence time under Carr--Purcell--Meiboom--Gill dynamical decoupling.}
\label{tab:roadmap}
\begin{ruledtabular}
\footnotesize\setlength{\tabcolsep}{4pt}
\begin{tabular}{IL{1.30in}L{0.90in}L{0.75in}L{0.90in}L{1.50in}L{0.60in}}
 & Method & Scale now & Time & Readout & Limited by & Status\\
\hline
\rowcolor{bandq0}\ic{rad} & PET / SPECT & \prop{mm} & \prop{min} & \prop{single shot} & \prop{count statistics; dose} & clinical\\
\rowcolor{bandq0}\ic{rad} & Photon-counting CT & \prop{0.125\,mm} & \prop{s} & \prop{single shot} & \prop{count statistics; dose} & clinical\\
\rowcolor{bandq0}\ic{opt} & Trionic MoS$_2$ voltage imaging & \prop{$\mu$m} & \prop{sub-ms} & \prop{single shot} & \prop{39--59\,$\mu$V/$\sqrt{\mathrm{Hz}}$; film brightness} & in cells\\
\rowcolor{bandq0}\ic{opt} & Comb breath analysis & \prop{bulk sample} & \prop{s--min} & \prop{averaged} & \prop{spectral interference; averaging} & \prop{in vitro}\\
\rowcolor{bandq1}\ic{mr} & NMR / MRI & \prop{mm} & \prop{s--min} & \prop{averaged} & \prop{thermal polarization} & clinical\\
\rowcolor{bandq1}\ic{mag} & SQUID-MEG & \prop{cm} & \prop{ms} & \prop{averaged} & \prop{sensor and ambient noise} & clinical\\
\rowcolor{bandq1}\ic{mag} & OPMs & \prop{cm} & \prop{ms} & \prop{averaged} & \prop{sensor and ambient noise} & clinical (trials)\\
\rowcolor{bandq1}\ic{mr} & Hyperpolarized $^{13}$C MRI & \prop{mm} & \prop{s} & \prop{averaged} & polarization decay, $T_1$ & clinical (trials)\\
\rowcolor{bandq1}\ic{mr} & Hyperpolarized NMR spect. & \prop{bulk sample} & \prop{s} & \prop{averaged} & \prop{polarization decay, $T_1$} & \prop{laboratory}\\
\rowcolor{bandq1}\ic{mr} & $^{129}$Xe MRI & \prop{mm} & \prop{s} & \prop{averaged} & \prop{polarization decay, $T_1$} & clinical\\
\rowcolor{bandq1}\ic{mr} & $^{23}$Na MRI & \prop{mm} & \prop{ms} & \prop{averaged} & \prop{low signal; fast $T_2^{*}$} & in vivo\\
\rowcolor{bandq1}\ic{mr} & ZULF-NMR & \prop{bulk sample} & \prop{s; $10^{3}$ scans} & \prop{averaged} & \prop{magnetometer noise} & \prop{laboratory}\\
\rowcolor{bandq1}\ic{rp} & Engineered radical pairs & \prop{cell, ensemble} & \prop{ns--$\mu$s spin; s readout} & \prop{averaged} & \prop{spin relaxation; readout contrast} & in vivo\\
\rowcolor{bandq1}\ic{mag} & NV diamond & \prop{200\,nm in a cell; nm--$\mu$m standoff} & \prop{$\mu$s per shot; 0.1--1\,s per estimate} & \prop{averaged, $10^{4}$ shots} & \prop{standoff; N spin bath sets $T_2^{*}$, surface spins $T_1$} & in vivo\\
\rowcolor{bandq1}\ic{hex} & Protein spin qubits & \prop{cell, ensemble} & \prop{$\mu$s spin at 80\,K; s readout} & \prop{averaged} & $T_2^{\mathrm{CPMG}}=16\pm2\,\mu$s at 80\,K; spin polarization lost within 100\,ns at 300\,K & in cells\\
\rowcolor{bandq2}\ic{single} & Antibunching counting & \prop{200\,nm} & \prop{ms--s} & \prop{coincidences} & \prop{photon budget; bleaching} & \prop{in vitro}\\
\rowcolor{bandq2}\ic{sqz} & Squeezed-light microscopy & \prop{200\,nm} & \prop{ms per pixel} & \prop{averaged} & 35\% SNR gain at fixed dose & in cells\\
\rowcolor{bandq2}\ic{sqz} & Squeezed-light particle tracking & \prop{1\,$\mu$m} & \prop{10\,$\mu$s} & \prop{averaged} & up to 2.4\,dB below shot noise at fixed power & in cells\\
\rowcolor{bandq2}\ic{sqz} & Squeezed-light spectroscopy & \prop{bulk sample} & \prop{s} & \prop{averaged} & \prop{squeezing after loss} & \prop{laboratory}\\
\rowcolor{bandq2}\ic{pair} & Imaging with undetected photons & \prop{35\,$\mu$m; 0.3\,mm at 8\,$\mu$m} & \prop{min} & \prop{averaged} & \prop{photon-pair rate} & \prop{in vitro}\\
\rowcolor{bandq2}\ic{pair} & NOON imaging & \prop{diffraction limit} & \prop{min} & \prop{coincidences} & \prop{small $n$; loss} & \prop{laboratory}\\
\rowcolor{bandq2}\ic{mag} & Entangled magnetometry & \prop{mm} & \prop{$\mu$s} & \prop{averaged} & \prop{decoherence; probe scattering} & \prop{laboratory}\\
\rowcolor{bandq2}\ic{pair} & Heralded-photon imaging & \prop{30\,$\mu$m} & \prop{min} & \prop{coincidences} & \prop{photon budget; background} & \prop{in vitro}\\
\rowcolor{bandq2}\ic{pair} & Q-ISM & \prop{260\,nm} & \prop{min} & \prop{coincidences} & \prop{coincidence rate} & \prop{in vitro}\\
\rowcolor{bandq2}\ic{pair} & ETPA & \prop{bulk sample} & \prop{s--min} & \prop{averaged} & bounds only & laboratory\\
\rowcolor{bandq2}\ic{pair} & QOCT & \prop{10\,$\mu$m depth} & \prop{min per depth scan} & \prop{coincidences} & \prop{photon-pair rate} & \prop{in vitro}\\
\rowcolor{bandq2}\ic{pair} & Entangled birefringence imaging & \prop{10\,$\mu$m} & \prop{min--h} & \prop{coincidences} & \prop{photon-pair rate} & in vitro\\
\end{tabular}
\end{ruledtabular}
\end{table*}

\begin{figure*}[t]
\centering
\includegraphics[width=\textwidth]{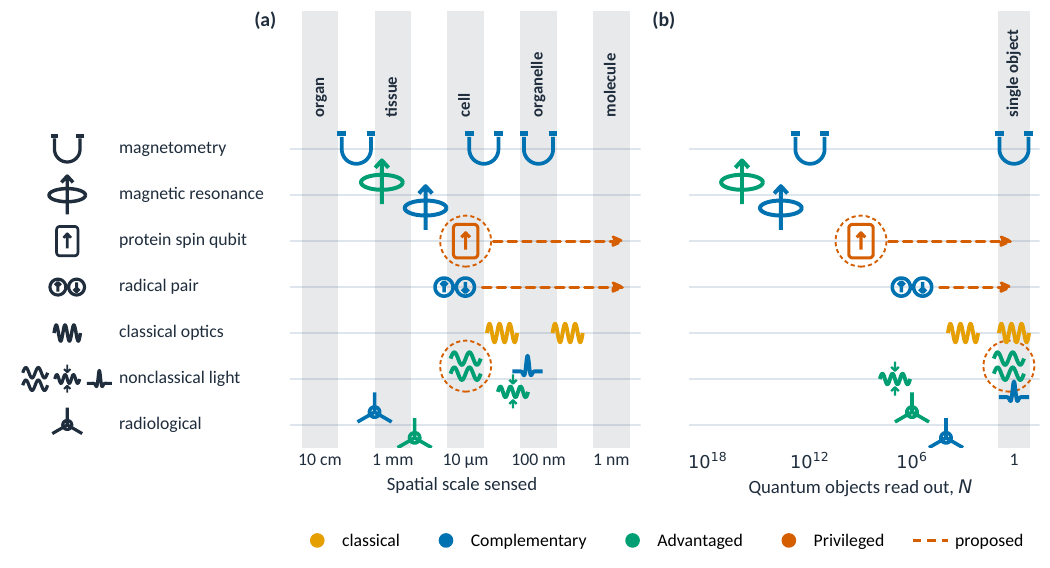}
\caption{From ensemble to single object. The quantum methods that work inside cells measure ensembles today, and measuring a single protein (dashed arrows) would demonstrate their proposed Privileged utility. (a) Spatial scale sensed today. (b) $N$, the number of quantum objects whose state carries the measured quantity. Color gives the utility, gold the classical methods of Sec.~\ref{sec:classical}, and a dashed ring a utility that is only proposed. }
\label{fig:roadmap}
\end{figure*}

We define $N$ as the number of spins,
photons, or other quantum objects whose state carries the measured quantity in one
independent reading. It runs from $10^{18}$ polarized nuclear spins in a hyperpolarized NMR
sample~\cite{ardenkjaerlarsen2003increase} down to the single electron spin of an NV center in a nanodiamond~\cite{aslam2023quantum}; near-surface NV ensembles in bulk diamond reach $10^{12}$. Probe
photons count when their state carries the signal, as in the interferometric and
photon-pair methods. In fluorescence, $N$ is the number of fluorophores read out. Table~\ref{tab:census} gives the order of magnitude of $N$ per resolution element and per reading. For a thermal spin ensemble, $N$ is the polarized excess, about $10^{-5}$ of the spins at 3\,T and body temperature. A SQUID reads one collective phase shared by all its Cooper pairs. Its noise comes from the junctions and readout electronics, without projection noise from independent quantum objects, so Table~\ref{tab:census} leaves its $N$ blank. A classical method does not read quantum objects, so $N$ does not apply. The baselines in Table~\ref{tab:census} are the classical methods each quantum method is compared with, and some of them, such as single-molecule localization, are Q0. Single-molecule detection is often described as reaching the quantum regime, but localizing one
molecule is Q0 because the fluorescence that carries its position is emitted from a
quantized level, and localizing a thousand molecules is Q0 for the same reason.

Table~\ref{tab:roadmap} records how each probe is read out, in a single shot, as an average, or in coincidence. A photon-counting detector reads each photon in a
single shot, and the reading is projective, since the photon is absorbed. A coincidence
measurement reads two or more detections together. An NV center at room temperature is
read as an average~\cite{barry2016optical}. Each shot is weak, with a contrast of a few
tens of percent that extracts a fraction of a bit, so the answer accumulates over
$10^{4}$ or more repetitions. An NMR ensemble is read as an average for the same reason, since the
induced voltage barely disturbs any one spin. How strongly a probe is read is a property
of each shot and not of $N$. A photon-counting CT reads a million photons per pixel,
each in a single shot, and a single NV center is one spin read as an average.

Time resolution runs from nanoseconds for a
radical-pair spin transient~\cite{burd2026magnetic} to minutes for a PET
frame~\cite{phelps2000positron}. NMR integrates for seconds to
record a spectrum and for hours to days to resolve a protein structure, and a single-molecule trace resolves microseconds or faster (Sec.~\ref{sec:classical}). 

Table~\ref{tab:roadmap} gives, for each quantum method, the spatial scale it senses today, the time resolution of one measurement, the readout (single shot, coincidence, or averaged), what limits its sensitivity, and its most advanced biological demonstration. Section~\ref{sec:roadmap} sets the next step for
each.

The phrase ``single quantum object'' has two meanings. It can mean the
spatial scale a method senses, a property of the target, or the number of probe objects
read out, a property of the probe. Figure~\ref{fig:roadmap} draws the two side by
side, every position an order-of-magnitude estimate taken from
Tables~\ref{tab:census} and~\ref{tab:roadmap}.
\section{Classical Imaging and Single-Molecule Biophysics at Their Limits}
\label{sec:classical}
Classical optical sensing and imaging are limited by quantum properties of light and matter even when they do not use coherence (Q1) or entanglement (Q2): light diffracts and interferes, detectors count photons one at a time, and molecules absorb and emit by fixed selection rules. At these limits a single quantum object (Q0) reports on the physical, chemical, and electromagnetic properties of its surroundings.

Optical imaging is limited by diffraction, at about $\lambda/2\mathrm{NA}$ for wavelength $\lambda$ and numerical aperture NA, and by shot noise. The diffraction limit has been derived under the assumption of intensity measurements, and optical mode selection can surpass the limit. Phase masks developed for astronomical coronagraphs~\cite{rouan2000four} led to optical vortices that separate two sources closer than the Rayleigh limit~\cite{tamburini2006overcoming}. Tsang \textit{et al.} later formulated the approach in quantum-information language~\cite{tsang2016quantum}. These methods work best for two sources and degrade quickly when there are many sources in view. The intensity diffraction limit, derived in wave optics, also follows from the uncertainty relation for a photon passing through an aperture, since confining its transverse momentum gives a positional uncertainty that scales with wavelength. That uncertainty
bounds the resolution of a conventional far-field image, the smallest separation at which two emitters shining at the same time can be distinguished in the recorded intensity, about 200\,nm for visible light. Localization, the precision with which one isolated emitter is located, is limited instead by the number of photons detected from that emitter and improves as its inverse square root~\cite{scheiderer2025minflux}. In a living sample, phototoxicity limits resolution as much as the uncertainty relation does, through the wavelength and dose of the illumination. Image formation is also limited by shot noise, the counting noise in the discrete stream of detected photons. Being limited by shot noise does not make a
measurement quantum in the sense of Sec.~\ref{sec:qhierarchy}, since shot noise arises even
for a classical light wave registered by a photon-counting detector. That noise sets the standard quantum limit, and squeezed light (Sec.~\ref{sec:light}) reduces the noise below it in one quadrature. Shot noise, diffraction, and phototoxicity trade off against one another and
against a fourth limit, time resolution, because averaging to reduce shot noise takes
time~\cite{mauranyapin2022quantum}.

Optical contrast comes from variation in scattering and absorption cross sections, in the populations and conversion rates of electronic states, or in the refractive index. All are set by electronic structure. Quantized levels fix where the resonances fall, and a measurement of the off-resonant response between them is classical (Sec.~\ref{sec:qhierarchy}). The first demonstrations of single-molecule optical
detection established that both absorption~\cite{moerner1989optical} and
fluorescence~\cite{orrit1990single} of individual quantum emitters could serve as reporters of their local environments. Photon bunching from the triplet state of each pentacene molecule helped show that one molecule was being observed~\cite{orrit1990single}, and gave the intersystem crossing rate of each molecule~\cite{bernard1993photon}. The apparatus was classical, but each probe was a single two-level system whose photon statistics, transition frequency, and excited-state lifetime reported on its chemical, mechanical, and electromagnetic surroundings. The quantum sensors of Sec.~\ref{sec:platforms} use the same arrangement, a single quantum object as a transducer with a classical readout, and differ in which property of that object they read. A lifetime or an emission rate does not carry the phase of a superposition, so reading it
is Q0. Reading the phase that a spin superposition accumulates is Q1. The photon statistics of
a single emitter become a Q2 resource when a measurement uses them, as in the antibunching
example of Sec.~\ref{sec:qhierarchy}.

We compare every quantum method of Sec.~\ref{sec:platforms} with the best available method, often one of these, and Table~\ref{tab:census} lists them as baselines. Recent reviews cover these methods
in depth~\cite{scheiderer2025minflux,nettels2024single,steves2024single,ginsberg2025interferometric,halvorsen2026beyond,martinezmartin2026evolving}.

\subsection{Benchmarks for Biology}
\label{sec:biobench}
A comparison of measurements in living matter has to account for whether the sample stays alive, how much light it absorbs and how that light is delivered, how the label perturbs its target, how densely the targets are packed, and whether the sample degrades the sensor. Cryo-electron tomography (cryo-ET) resolves macromolecular complexes inside cells, to 7.7\,\AA\ by subtomogram
averaging in intact tissue, but only after the cell has been vitrified and, if thick, milled
into a lamella thinner than 300\,nm~\cite{majumder2025in}.

Light damage depends on wavelength and delivery as well as on dose. In a standardized
assay on Chinese hamster ovary (CHO) cells, 0.6\,J/cm$^{2}$ of 385\,nm light delayed mitosis,
whereas 475 and 630\,nm light needed 60\,J/cm$^{2}$ for comparable delays~\cite{delrosario2025photofitt}. At an equal
6\,J/cm$^{2}$, slow confocal scanning at low power delayed division more than fast scanning at
high power. All of these doses are
comparable to those of standard widefield imaging~\cite{delrosario2025photofitt}. To compare methods
at equal cost to the sample (Sec.~\ref{sec:cap}), an experimenter therefore has to give the
wavelength and time course of the illumination as well as the dose.

An antibody can place a dye up to 15\,nm from its target, introducing a linkage error large enough to
dominate a nanometer localization~\cite{scheiderer2025minflux}, whereas a self-labeling
protein tag reduces it to an estimated 3\,nm~\cite{deguchi2023direct}. A dye on a flexible linker can move, and a dye whose dipole cannot rotate freely can shift its own apparent position~\cite{engelhardt2011molecular,lew2013rotational}. Optical tweezer methods typically use bead handles that can bind to several motor proteins at once, in undefined ways~\cite{deguchi2023direct}. With effort one can get to a single molecule, but the bead is large, 500 to 1000\,nm, and depending on the size of the probe molecules, their binding geometry, and their compliance, it can greatly affect the position measurement, for example if the bead rotates while translating. Localization microscopy needs activated fluorophores sparse enough in each camera frame that no two are active within one diffraction-limited spot~\cite{scheiderer2025minflux}, and
scattering methods do not need a label but lack molecular specificity~\cite{ginsberg2025interferometric}. A confocal volume of 1\,fL holds on average 0.6 molecules at 1\,nM and 600 at 1\,$\mu$M. To watch one molecule bind a partner of micromolar affinity, an experiment therefore needs a smaller observation volume or another way around the diffraction limit~\cite{white2023strategies}. Table~\ref{tab:classical} lists the scale, speed, and limiting factor of each classical method, where for single-molecule F\"orster resonance energy transfer (smFRET) and force spectroscopy the scale is the range of the measured quantity.

\begin{table*}[t]
\caption{Each classical method that resolves structures 10 to 100\,nm across in a cell needs vitrification, a label, or a high light dose, or lacks molecular specificity. TIRF, total internal reflection fluorescence; STED, stimulated emission depletion; SIM, structured illumination microscopy; PALM, photoactivated localization microscopy; STORM, stochastic optical reconstruction microscopy; ROCS, rotating coherent scattering.}
\label{tab:classical}
\begin{ruledtabular}
\footnotesize\setlength{\tabcolsep}{4pt}\renewcommand{\arraystretch}{1.7}
\begin{tabular}{L{1.25in}L{1.05in}L{1.00in}L{0.90in}L{1.45in}L{0.60in}}
Method & Scale & Time & Living cell & Limited by & Ref.\\
\hline
\rowcolor{bandbase}Cryo-ET & 7.7\,\AA\ (average) & none (vitrified) & no & vitrification, lamella $<300$\,nm, crowding & \cite{majumder2025in}\\
Widefield, confocal, TIRF & $\sim$200\,nm & 10--100 frames/s & yes & diffraction, dose, label & \cite{scheiderer2025minflux,nettels2024single}\\
\rowcolor{bandbase}STED; SIM & $\sim$35\,nm; $\sim$130\,nm & not reported; 20 frames/s & yes & depletion intensity; dose & \cite{scheiderer2025minflux,junger2022rocs}\\
PALM, STORM & a few nm in fixed cells, coarser in live cells & thousands of frames per image & yes & sparse photoswitchable fluorophores, time & \cite{betzig2006imaging,scheiderer2025minflux}\\
\rowcolor{bandbase}MINFLUX tracking & 2\,nm (2D); 3.9\,nm (3D) & 1\,ms (2D); 3.0\,ms (3D) & yes & ultralow label density, one emitter at a time, 10--50\,kW/cm$^{2}$ & \cite{deguchi2023direct,scheiderer2025minflux}\\
smFRET & distances below 10\,nm & $\sim$10\,ns to days & limited & antibunching at the dye lifetime, photon count rate, bleaching & \cite{nettels2024single,steves2024single}\\
\rowcolor{bandbase}Single-molecule spectroscopy in cells & 100\,nm grid & 0.4--1\,ms per displacement & yes & sparse emitters, dye delivery into the cell & \cite{steves2024single}\\
iSCAT, mass photometry & single proteins down to about 10\,kDa, diffraction-limited image & $\mu$s tracking of labels & yes & no specificity, speckle, dense interior & \cite{ginsberg2025interferometric,taylor2019interferometric,boateng2025multiparametric}\\
\rowcolor{bandbase}ROCS; rheoSCAT & 160\,nm; $\sim$400\,nm & 10\,ms frames; spectra to 50\,kHz & yes & no specificity, 2.5\,min per rheoSCAT image & \cite{junger2022rocs,mauranyapin2025label}\\
Optical and magnetic tweezers & pN force, nm to base-pair extension & set by bead tracking (camera or interferometer) & cell tension, yes; protein unfolding, no & bead handles, force per trap falls as 1/(number of traps) & \cite{neuman2004optical,shaevitz2003backtracking,halvorsen2026beyond,martinezmartin2026evolving}\\
\rowcolor{bandbase}Confinement microscopy (CLiC) & $\sim$20--150\,nm (photon-count dependent) & 10--10{,}000 frames/s (detector dependent) & no (in solution) & confinement geometry (sets concentration); frame rate and SNR & \cite{leslie2010convex,kamanzi2024quantitative,kamanzi2026single}\\
\end{tabular}
\end{ruledtabular}
\end{table*}

\subsection{Fluorescence from Widefield to the Single Molecule}
\label{sec:superres}
A fluorescent label picks out one molecular species among thousands in a living cell.
Widefield, confocal, and total internal reflection fluorescence (TIRF) microscopes are
diffraction-limited to about half the wavelength of light~\cite{scheiderer2025minflux,junger2022rocs}.
Stimulated emission
depletion (STED) microscopy quenches fluorescence outside the center of a doughnut-shaped
depletion beam, shrinking the effective spot to about 35\,nm at a depletion intensity far
above the saturation intensity of the dye~\cite{scheiderer2025minflux}. Structured illumination microscopy (SIM) doubles the
resolution, to about 130\,nm at 20 images per second~\cite{junger2022rocs}. Single-molecule
localization microscopy, of which photoactivated localization microscopy (PALM) and stochastic
optical reconstruction microscopy (STORM) are forms, activates a sparse subset of fluorophores
in each camera frame and locates each to a few nanometers in fixed cells. One image is built
from millions of positions over thousands of
frames~\cite{betzig2006imaging,scheiderer2025minflux}.

Minimal photon flux (MINFLUX) microscopy places a doughnut-shaped beam with a central
intensity minimum at several points around one emitter. An emitter near the minimum emits
few photons, so each detected photon narrows its position sharply. For a scan pattern of diameter $L$ and $N_{\mathrm{ph}}$ detected photons, the precision is at best $L/\sqrt{8N_{\mathrm{ph}}}$~\cite{scheiderer2025minflux}. In living cells MINFLUX followed the 16\,nm steps of a labeled kinesin head along microtubules, with a precision of 2\,nm at 1\,ms in two
dimensions and 3.9\,nm at 3.0\,ms in three~\cite{deguchi2023direct}. MINFLUX tracks one emitter at a time, so the labels must be sparse. Its illumination reaches 10 to 50\,kW/cm$^{2}$~\cite{scheiderer2025minflux}.

F\"orster resonance energy transfer (FRET) between single molecules reads the distance between a donor and an acceptor dye from the transfer efficiency, which depends on the inverse sixth power of their separation. With many FRET labels and Bayesian inference, the method generalizes to a nanopositioning system~\cite{nagy2018precision}. smFRET has followed conformational changes of proteins, DNA, and RNA on timescales
from nanoseconds to days~\cite{nettels2024single,schanda2024nmr,conoannieves2025ligand}.
Distance dynamics faster than about 10\,ns are hard to separate from the antibunching of the
dyes, and detection efficiency and bleaching hold the count rate below about
$10^{5}$\,s$^{-1}$ per molecule. Zero-mode waveguides (ZMWs) raise that rate and reach dynamics of a
few nanoseconds~\cite{nettels2024single}, and correlating fluorescence lifetimes resolves
microsecond transitions~\cite{otosu2015microsecond,cullinane2025evidence}. Combining ZMWs with convex lens-induced confinement (CLiC), which holds molecules in view between two surfaces without tethering them~\cite{leslie2010convex}, has raised the concentrations at which single molecules can be imaged~\cite{elting2013single}. With CLiC and alternating laser excitation, FRET has measured the mRNA payload and structure of individual lipid nanoparticles designed for drug delivery~\cite{kamanzi2026single} and followed their fusion out of equilibrium after a change in solution pH, which bears on how the particles behave in cells~\cite{kamanzi2024quantitative}. Single-molecule biophysics aims to connect controlled measurements \textit{in vitro} with measurements in living cells, but smFRET inside living cells remains less common than \textit{in vitro}~\cite{steves2024single}. There, emission spectra recorded molecule by
molecule report membrane polarity, pairs of localizations a millisecond apart give the
diffusivity on a 100\,nm grid, and the excitation spectra of a genetically encoded sensor give
pH maps of mitochondria at 0.8\,s per frame~\cite{steves2024single}. Multimodal scanning confocal microscopes under development aim to detect single-molecule dynamics in cells using multichannel fluorescence, in combination with label-free, light-scattering-based detection of nanoparticles, subcellular structures, and local cell morphology~\cite{boateng2026confocal}.

\subsection{Label-Free, Scattering, and Force Methods}
\label{sec:iscat}
Brightfield, phase-contrast, and differential interference contrast (DIC) microscopy image the interference between light scattered by the sample and light transmitted without scattering~\cite{ginsberg2025interferometric}. iSCAT microscopy applies the
same principle to single molecules, with a reference reflected from the coverslip. For a small particle, the interference term is linear in the scattered field and exceeds the scattered intensity, which falls as the square of the particle volume. The contrast of a protein is therefore linear in its mass, the basis of mass photometry~\cite{ginsberg2025interferometric,piliarik2014direct,young2018quantitative}. Shot noise limits its precision~\cite{ginsberg2025interferometric}. iSCAT detects single proteins down to about 10\,kDa as they land on glass. A fiber Fabry--P\'erot microcavity detects
unlabeled molecules down to 1.2\,kDa in solution~\cite{needham2024label}. Combined with CLiC and confocal fluorescence, iSCAT measures the mass, size, and mRNA cargo of single lipid nanoparticles at once, and because confinement allows long observation, it follows these properties in real time as the pH of the solution changes~\cite{boateng2025multiparametric}. In living cells iSCAT
has tracked gold-labeled membrane proteins at microsecond
resolution~\cite{taylor2019interferometric} and imaged the 50\,nm tubules of the endoplasmic
reticulum~\cite{ginsberg2025interferometric,boateng2026confocal}. Without a label it lacks molecular specificity,
and in dense regions such as the nucleus, neighbors at different depths blur the image~\cite{ginsberg2025interferometric}. Confocal scattering microscopy nonetheless characterizes nanoparticles, subcellular structures, and cell shape in living cells without labels, and can be performed at the same time as fluorescence microscopy~\cite{boateng2026confocal}.

Rotating coherent scattering (ROCS) microscopy sums the speckle patterns of a beam swept
through the full azimuth within one 10\,ms exposure. In total internal reflection it images
the cortex of living cells without labels at 160\,nm resolution, one frame every 10\,ms,
though flat membranes scatter too little to be seen~\cite{junger2022rocs}. Where ROCS uses coherent light, one chip-based method lights the sample with the photoluminescence of a silicon nitride waveguide. Through the evanescent field this light arrives from many mutually incoherent sources, so algorithms written for fluorescence, such as structured illumination and intensity-fluctuation analysis, apply without a label. In tissue sections the method improves resolution 1.9 to 2.8 times over the diffraction limit, and it resolves nanobeads 180\,nm apart. Living cells have not yet been imaged~\cite{jayakumar2025chip}. rheoSCAT is a
confocal interferometric scattering microscope whose laser is quiet enough to record the light
the cytoplasm scatters at one point up to 50\,kHz. The power spectrum shows the crossover
from elastic to viscous response at a few kilohertz. A scan of 50 by 50 points maps the ratio
of storage to loss modulus across a living cell at about 400\,nm resolution in 2.5 minutes,
without a tracer and not yet in absolute units~\cite{mauranyapin2025label}.

Optical tweezers, magnetic tweezers, and the atomic force microscope apply piconewton forces
through a bead or a cantilever and read the extension of a tethered
molecule~\cite{neuman2004optical,martinezmartin2026evolving}. An optical trap resolved the
backtracking of a single RNA polymerase at near-base-pair
resolution~\cite{shaevitz2003backtracking}, mechanical unzipping separated the strands of
DNA~\cite{essevazroulet1997mechanical}, and a force clamp measures how a reaction in a single
polyprotein depends on force~\cite{popa2013force}. The overstretching plateau of DNA near 65\,pN~\cite{smith1996overstretching} reflects strand separation or an elongated, base-paired S-DNA, depending on sequence, ionic conditions, and how the strands are constrained~\cite{rouzina2001force,king2013revealing}. Multiplexed instruments, using centrifugal~\cite{halvorsen2010massively,yang2016multiplexed}, acoustic~\cite{sitters2015acoustic}, magnetic, or hydrodynamic force~\cite{halvorsen2026beyond}, run hundreds to tens of thousands of single-molecule force measurements in parallel. Other techniques, such as chip-based confinement~\cite{berard2018miniaturized}, may raise that number. Optical traps can also be multiplexed, but their scale is limited because laser power is typically divided among the traps~\cite{halvorsen2026beyond}, except in approaches such as nanophotonic standing-wave array traps~\cite{soltani2014nanophotonic}. Genetically encoded FRET
tension sensors report piconewton forces inside living cells~\cite{grashoff2010measuring}, but
no instrument yet applies force to a single protein in its native place inside a cell and
reads its unfolding~\cite{martinezmartin2026evolving}.

\section{Quantum Sensing and Control}
\label{sec:platforms}
\begin{figure*}[t]
\centering
\includegraphics[width=\textwidth]{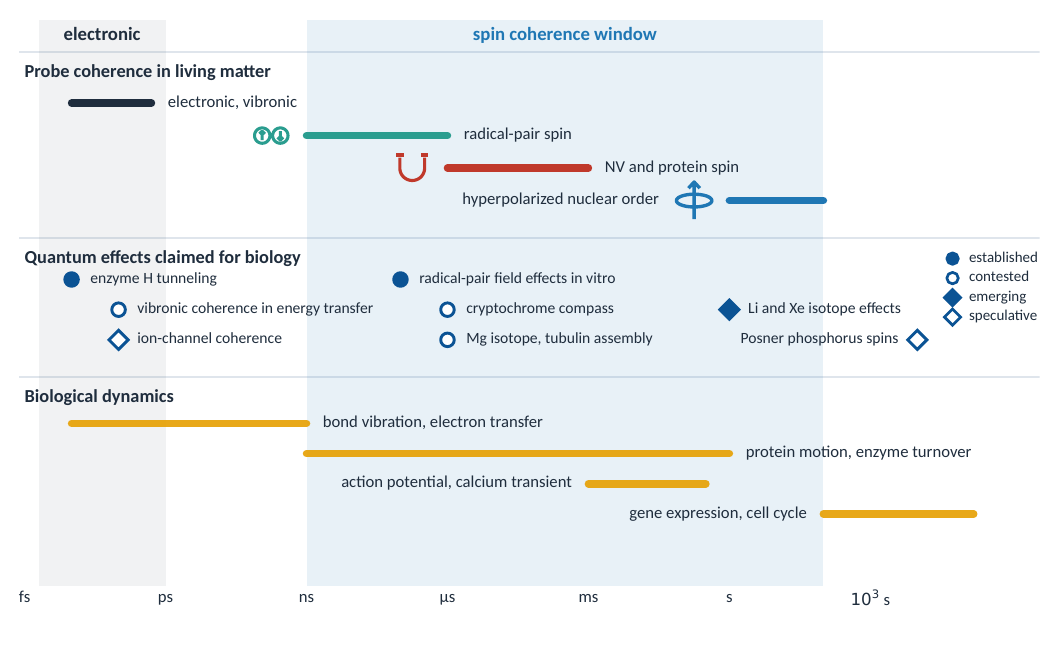}
\caption{The spin coherence window. Top, spin and electronic lifetimes of probes, the longest measured in or near living matter: radical pairs \textit{in vitro} and in a nematode, NV centers in cultured cells, the protein spin qubit in purified protein at 80\,K and at room temperature, and hyperpolarized nuclear order, for which the lifetime is $T_1$. Middle, the quantum effects claimed for biology in Sec.~\ref{sec:qbiology} that rest on a coherence time, placed by that time and marked by the standing of the evidence; for enzyme tunneling the proton's vibrational period is used. Bottom, the timescales of biological dynamics. Values are orders of
magnitude.}
\label{fig:decoherence}
\end{figure*}
Inside living matter, only spin states stay coherent for as long as a protein takes to change its conformation (Fig.~\ref{fig:decoherence})~\cite{cao2020quantum}. One coherent evolution of a spin probe fits inside a single enzyme turnover, action potential, or calcium transient. Most readouts, however, average $10^{4}$ or more evolutions (Table~\ref{tab:roadmap}) and so report a mean over many events. We take the quantum methods of
Table~\ref{tab:census} one channel at a time, in the order of the rows of Fig.~\ref{fig:roadmap}. 

\subsection{Magnetometry}
\label{sec:magnetometry}
Non-invasive magnetic recording of neural and cardiac activity is limited by the small fields that physiological currents produce. Magnetic fields associated with brain activity are typically in the femtotesla (fT) range, whereas cardiac magnetic signals are generally in the picotesla (pT) range~\cite{hamalainen1993magnetoencephalography}. SQUIDs and zero-field OPMs reach femtotesla sensitivity, but SQUIDs need cryogenic cooling, and zero-field OPMs need magnetic shielding to avoid saturation and keep their sensitivity~\cite{aslam2023quantum}. When operated at finite background magnetic fields, OPMs and NV ensemble sensors in diamond typically achieve picotesla sensitivity, so an unshielded wearable OPM or NV sensor can record the heart but not the brain. Ambient fields in a clinic fluctuate at the microtesla ($\mu$T) scale, 6 to 9 orders of magnitude above the biological signals, so suppressing that background and telling physiological signals apart from it remain the main obstacles to magnetic sensing in hospitals and other unshielded settings.

SQUID magnetoencephalography has recorded the magnetic field of the brain since the early
1970s~\cite{cohen1972magnetoencephalography}, with a noise level of order a femtotesla per
root hertz~\cite{aslam2023quantum}. The SQUID must be held at cryogenic temperature, which keeps the sensors away from
the scalp. Commercial OPMs reach about 10\,fT\,Hz$^{-1/2}$ without cryogenics and sit on the
scalp~\cite{aslam2023quantum}. Feys \textit{et al.} recorded five children with epilepsy with
32 on-scalp OPMs and with cryogenic MEG. The OPMs recorded the interictal discharges at 2.3 to
4.6 times the amplitude and, in four of the five children, with a 27 to 60\% higher signal-to-noise ratio, and the two systems
placed the sources 5 to 16\,mm apart~\cite{feys2022onscalp}. The OPM noise floor is about three
times that of a clinical SQUID~\cite{aslam2023quantum}, so the gain comes from proximity to the
source. The proximity gain makes OPM-MEG Advantaged in Table~\ref{tab:census}. Recorded together with EEG, it is also Complementary (Sec.~\ref{sec:cap}).

Nanodiamonds carrying NV centers can be delivered into living cells and organisms to measure local physical and chemical properties. In spin-lattice relaxation (\(T_1\)) measurements, magnetic fields fluctuating near the frequency of the NV spin transition speed up relaxation. Paramagnetic reactive oxygen species (ROS) add to that noise, so the NV relaxation rate tracks the local ROS concentration~\cite{WuBW22}. The reported sensitivity reaches nanomolar concentrations, so far in solution with physiological salt and protein~\cite{perona2020nanodiamond}. Surface chemistry can turn other variables into noise at the NV transition. A pH-responsive surface, for example, changes its electric noise with acidity, so \(T_1\) relaxometry reads pH between 3 and 7~\cite{fujisaku2019ph}, and it has tracked the comproportionation reaction in eumelanin in a living cell by detecting and quantifying semiquinone radicals~\cite{LuVW+24}. Charge transfer between the diamond and its biological surroundings can also change the surface charge and shift the NV spin resonances, including the zero-field splitting, and such shifts have been correlated with changes in cellular state~\cite{zvi2026probing}. Nanodiamonds also measure temperature in living cells~\cite{kucsko2013nanometre}, building on thermometry with single NV centers in bulk diamond~\cite{neumann2013high}. Considerable care has to be taken, because surface chemistry can lead to wrong readings; once measures against this are taken, no significant temperature changes upon metabolic stimulation are found, a finding consistent with heat diffusion and expected physiological heating rates~\cite{sow2025high}.

Each of these readings has a classical counterpart in the same living cell, such as the
fluorescent pH and lifetime probes of Sec.~\ref{sec:superres}~\cite{steves2024single}. The NV pH reading measures the same quantity as a fluorescent pH indicator, so it is Advantaged if it measures pH more precisely at the same light dose, and otherwise it is only an alternative method. For radicals
the nanodiamond reads the magnetic noise of the unpaired electrons, whereas fluorescent indicators report a chemical reaction with them~\cite{kalyanaraman2012measuring}, and that reading is Complementary too. To claim an advantage inside a cell, an experiment would have to compare the NV and fluorescent readings at the same light dose and wavelength
(Sec.~\ref{sec:biobench}).

 Dipolar-coupled NV ensembles have been used to amplify weak signals by probing collective many-body dynamics rather than treating each spin as an independent sensor. Gao \textit{et al.} first demonstrated a 6.7\% many-body amplification of the signal, which did not by itself improve the net sensitivity~\cite{gao2025signal}. The same group later reported a metrological gain of up to 7.9\,dB~\cite{gao2026nanoscale}. The absolute sensitivity of these experiments does not yet surpass that of larger conventional NV ensembles, but such a gain would help where the number of addressable spins cannot simply be increased, because sensor size, optical power, heating, or photon budget limit the usable ensemble. Wu \textit{et al.} demonstrated spin squeezing 0.5\,dB below the uncorrelated-spin limit in a two-dimensional dipolar-interacting NV ensemble~\cite{wu2025spin}. To give a practical sensing advantage, squeezing needs readout near the spin-projection noise limit, where reduced quantum fluctuations directly improve precision.

\subsection{Magnetic Resonance}
\label{sec:mr}
Clinical MRI reads the precession of thermal proton spins, and its signal is set by a
polarization of about ten parts per million at 3\,T. Hyperpolarization raises that
polarization by orders of magnitude. Dissolution dynamic nuclear polarization transfers electron polarization to $^{13}$C nuclei at low temperature and delivers the sample into solution~\cite{ardenkjaerlarsen2003increase}; it, or parahydrogen-induced polarization~\cite{BowersW86,BowersW87,ReineriBA15,KnechtBB21,DagysKP24}, gives a more than 10{,}000-fold signal enhancement. Injected as [1-$^{13}$C]pyruvate, the polarized nuclei report their conversion to
lactate in a patient's prostate within a minute~\cite{nelson2013metabolic}.  That
conversion is the Warburg shift toward aerobic glycolysis that marks a tumor, and the
image shows the flux itself rather than where the tracer accumulated. The polarization decays with a $T_1$ of about a minute in solution~\cite{deh2024first}, so every acquisition has to finish within about a minute. Table~\ref{tab:roadmap} lists this decay as the limit of the method. Hyperpolarized MRI can also measure pH~\cite{gallagher2008magnetic,trofimov2026selective} and temperature~\cite{gottwald2025temperature}. Hyperpolarization will enable measurements on small cell clusters with inductive detection and, eventually, on a single cell when combined with better detection than inductive. A promising combination of nanodiamonds and hyperpolarization is the generation of hyperpolarized nanodiamonds and their insertion into cells. Significant hyperpolarization has been achieved in nanodiamonds~\cite{dutta2014enhanced,blinder2025hyperpolarization}, but in-cell MRI tracking remains to be realized. Hyperpolarized $^{129}$Xe,
polarized by spin exchange with optically pumped rubidium and inhaled, images the lung in a single breath-hold~\cite{mugler1997mr}. Protocols for multi-site trials exist~\cite{niedbalski2021protocols}, and the Food and Drug Administration (FDA) approved it for ventilation imaging in December 2022~\cite{fda2022xenoview}. Ventilation mapping is Complementary, since $^{133}$Xe scintigraphy also maps ventilation. The dissolved-phase signal is
Privileged. Xenon that crosses into the interstitial barrier and into red blood cells
resonates at shifted frequencies, so one spectrum separates airspace, barrier, and
capillary uptake, and no other method images that gas transfer directly~\cite{driehuys2006imaging,simmons2024hyperpolarized}. At the other end of the field scale, zero- to
ultralow-field (ZULF) NMR read out with an atomic magnetometer resolves the $J$-couplings of
small biomolecules without a superconducting magnet, after prepolarization in a permanent magnet~\cite{put2021zero}. With prepolarization and SQUID detection, MRI at about 130\,$\mu$T has imaged the human brain~\cite{inglis2013mri}. In gel phantoms, $T_1$-weighted contrast grows strongly at such fields~\cite{lee2005squid}. In prostatectomy specimens measured \textit{ex vivo} at 132\,$\mu$T, the $T_1$ of cancer was about 0.7 times that of normal tissue. The ratio comes from a weak fit ($R^2=0.30$) extrapolated to pure cancer~\cite{busch2012measurements}. Portable 64\,mT scanners with coil detection are already in clinical use~\cite{sheth2021assessment}. A SQUID scanner needs cryogenics, so clinicians would choose it only for contrast that appears at microtesla fields. ZULF NMR, SQUID-detected MRI, and portable 64\,mT MRI read a precession phase and are Q1. MRI tuned to $^{23}$Na images sodium, the ion whose inward current drives the action potential. The $^{23}$Na nucleus has spin 3/2, and its quadrupolar relaxation~\cite{chubak2023quadrupolar} is fast where the ion is restricted~\cite{yu2026neuronal}. At 7\,T, sodium signals in human motor regions change during a hand motor task~\cite{bydder2019dynamic}. At 14\,T, a sodium signal weighted by fast relaxation fell by 2--3\% in rodent somatosensory cortex 10--30\,ms after forepaw stimulation, and the drop tracked glutamate release~\cite{yu2026neuronal}. Another group infers neuronal magnetic fields in the human brain from the phase of the proton free-induction decay~\cite{qian2026quantum}. Neither of these millisecond readouts has yet been reproduced by an independent laboratory. An earlier fMRI signal on the same millisecond scale, attributed directly to neurons, failed independent replication~\cite{choi2024no}. NMR has also determined a protein structure inside living \textit{E. coli}~\cite{sakakibara2009protein}, averaged over the protein molecules in many cells. Optically read NV centers in diamond extend NMR from macroscopic samples to microscopic volumes~\cite{du2024single,smits2019two,allert2022microfluidic,briegel2025optical}, with spectroscopy of a single cell as the goal~\cite{neuling2023prospects}.  Deuterium metabolic imaging of
deuterated glucose maps lactate production in patients with brain tumors~\cite{defeyter2018deuterium},
so hyperpolarized $^{13}$C MRI is not Privileged, and Table~\ref{tab:census} leaves it at Complementary and Advantaged (Sec.~\ref{sec:cap}).

\subsection{Protein Spin Qubits}
\label{sec:proteinqubits}
In 2025, Feder \textit{et al.} demonstrated a genetically encodable spin qubit based on the metastable triplet state of enhanced yellow fluorescent protein (eYFP). Optical excitation populates an $S=1$ triplet manifold that encodes the qubit, and optically activated delayed fluorescence (OADF) reads it out by repumping to a higher-lying triplet state followed by spin-selective reverse intersystem crossing. The scheme gave optical initialization, coherent microwave control, and optical readout, with coherence times approaching 16~$\mu$s under dynamical decoupling at liquid-nitrogen temperature. At room temperature the spin polarization is lost to spin-lattice relaxation within about 100~ns. Coherent control in human cells was carried out at 175\,K. Room-temperature detection used a bacterial pellet that had been stored at $-20\,^{\circ}$C and thawed, and the authors report no viability assay. Feder \textit{et al.} estimate sensitivities of at most 5.11~$\mu$T~Hz$^{-1/2}$ for AC magnetic fields at liquid-nitrogen temperature and 2.7~mT~Hz$^{-1/2}$ for DC fields at room temperature, for at most about 1.3~fmol ($773\times10^{6}$ molecules) of protein. These sensitivities are far poorer than those of solid-state quantum sensors, but the cell makes this sensor itself, and the reduced distance to the target can make up for some of the loss in sensitivity due to the strong distance dependence of the signal. Flavoproteins, including iLOV, a genetically encoded tag built from a light-oxygen-voltage (LOV) domain, have also been read by electron spin resonance (ESR) in intact \textit{E. coli}, by continuous-wave ESR at room temperature and by pulsed ESR at 150 to 180\,K~\cite{chauvire2025flavoproteins}.

Whereas nanodiamonds must be delivered into cells and then localized to their targets, a protein qubit is made by the cell and can be genetically fused to a chosen protein, organelle, or structure, which gives deterministic delivery and molecular-scale targeting. Being smaller, it can also sit closer to its target than a nanodiamond, and dipolar fields, which fall as $1/r^3$, and other short-range interactions grow quickly as that distance shrinks. A qubit at a defined molecular site could report local structure, interactions, or dynamics in an intact biological system without introducing a nanoparticle.

Photobleaching ends interrogation within about 15\,s to 40 minutes depending on laser power, measured at 4\,K~\cite{feder2025fluorescent}, and rapid spin-lattice relaxation limits room-temperature coherence to the sub-microsecond regime. Cooling slows spin-lattice relaxation, but a cell at 175\,K is frozen and its metabolism has stopped. The photophysics and spin dynamics of the protein have to be engineered so that coherent sensing works under physiological conditions.

\subsection{Radical Pairs}
\label{sec:radicalpairs}
Light or a redox reaction creates two radicals at once, each with one unpaired electron, and the two electron spins start in a correlated singlet or triplet state, depending on how the pair formed. Each electron then precesses in its own local magnetic field, set by its coupling to nearby nuclear spins (hyperfine interaction) and to an applied field (Zeeman interaction), so the pair oscillates between singlet and triplet. When the two radicals have different $g$ factors, the applied field alone also drives this oscillation ($\Delta g$ mechanism). Singlet and triplet pairs recombine into different products, so a field that alters the oscillation changes the yield of each product. Chemists call this the radical pair mechanism (RPM). When one product fluoresces, its fluorescence reports the associated spin dynamics. A radical pair becomes a probe when its spin state is read out and driven from outside the cell.  In purified cryptochrome and in the fluorescent LOV-domain reporter iLOV, radio waves at
the electron spin resonance changed the photoluminescence, and for iLOV a magnetic-field gradient made the resonance frequency depend on position, so a radio wave at one frequency changed the photoluminescence in only one region of the sample~\cite{meng2026optically}. Radical pairs in flavin attached to synthetic DNA have also been read by the same optical resonance, with DNA nanotechnology placing the spins to single-base precision~\cite{meng2026dna}. In living
bacteria expressing the engineered flavoprotein MagLOV, the same resonance was detected at room temperature, in a single cell with a sensitivity of 26\,$\mu$T\,Hz$^{-1/2}$~\cite{abrahams2026quantum}. Magnetic-field gradients also encode position without spatially resolved optical detection. With an MRI birdcage coil and a gradient of 0.95\,T\,m$^{-1}$, two bands of cells at different depths were located to within 0.6\,mm of their known positions, and the ODMR linewidth set the point-spread function at 3\,mm~\cite{abrahams2026quantum}. In a
nematode expressing a
red fluorescent protein, radio waves near the resonance of the protein--flavin pair
changed the emission in a living animal~\cite{burd2026magnetic}. Each optical reading takes seconds and integrates the fluorescence of all the labeled proteins in a cell, whereas the spin-correlated state of one pair lasts nanoseconds to microseconds. The reading is therefore an average over many proteins and many reaction cycles. The ODMR reading adds a spin measurement to the fluorescence of an expressed protein, so it is Complementary. A single pair read at one chosen protein in a living cell would be Privileged. In Fig.~\ref{fig:roadmap} a dashed arrow marks the step from an ensemble of pairs to a single pair, as it does for the protein spin qubit.

\subsection{Light}
\label{sec:light}
Light is the one channel in which a Q2 resource has improved a measurement of a living
sample. Squeezing was first used in spectroscopy on atoms in 1992~\cite{polzik1992spectroscopy}, and on a living cell in 2013, when amplitude-squeezed light tracked lipid granules diffusing through the cytoplasm of yeast with a sensitivity 2.4\,dB past the quantum noise limit at fixed optical power~\cite{taylor2013biological}.
In a stimulated Raman microscope it lowered the noise floor below shot noise and raised
the signal-to-noise ratio by 35\% at an illumination already set by
photodamage~\cite{casacio2021quantum}, so the gain came without more light on the
cell. The gain is a constant factor, fixed by how much squeezing remains after loss between source and detector. A biological sample is lossy, so the factor is modest. Squeezing helps only a measurement already limited by shot noise. iSCAT and stimulated Raman microscopy have reached that limit with classical light~\cite{ortegaarroyo2014label,freudiger2014stimulated}. So has an evanescent-field biosensor, which detected single unlabeled proteins at intensities four orders of magnitude below those used by microcavity and plasmonic sensors~\cite{mauranyapin2017evanescent}. Squeezed light has since made stimulated Raman imaging of live cells about 20\% faster~\cite{terrasson2024fast} and Brillouin imaging less damaging, with about threefold better sample viability~\cite{li2024harnessing}.

Taylor \textit{et al.} determined the exponent of the granules' subdiffusive motion, which
reports the viscoelasticity of the cytoplasm, with 22\% better precision, equivalent to a 64\%
faster measurement. Against a classical tracker with perfect detection efficiency the margin is
1.7\,dB. The comparison was made at equal probe intensity, 1\,$\mu$W\,$\mu$m$^{-2}$. The cell was held by a 170\,mW trapping beam at 1064\,nm, which put far more light on it than the probe did~\cite{taylor2013biological}, so photodamage did not limit the probe intensity. The squeezed tracker is therefore Advantaged at fixed probe intensity, against the same tracker run with coherent light. rheoSCAT now reads the
viscoelastic response of the cytoplasm without a tracer (Sec.~\ref{sec:iscat}), and its signal
stays above shot noise up to 50\,kHz~\cite{mauranyapin2025label}, so squeezed light would
improve it only near the top of its band.

In a NOON state, a superposition of $n$ photons in one arm of an
interferometer with none in the other, the phase sensitivity improves from
$1/\sqrt{n}$ toward $1/n$, and polarization microscopy with
$n=2$ and $3$ has resolved birefringent structure below the shot-noise
limit~\cite{israel2014supersensitive}. Loss confines practical states to a few photons.
Photon pairs also serve without an interferometer, in schemes that use their
correlations directly. A heralded pair forms an image with very few photons on the sample~\cite{morris2015imaging} and has measured the fluorescence lifetime of a dye in solution~\cite{harper2023entangled}. An undetected-photon microscope
illuminates in the mid-infrared and detects in the near-infrared, where silicon cameras have high efficiency and low noise~\cite{kviatkovsky2020microscopy}. Entanglement in position and polarization has
imaged fixed zebrafish and brain sections~\cite{zhang2024quantum}. The antibunching of single emitters sharpens a quantum image scanning microscope
(Q-ISM)~\cite{tenne2019super}, and quantum optical coherence tomography (QOCT) uses the
dispersion cancellation of an entangled pair to resolve depth~\cite{nasr2009quantum}. Entangled two-photon absorption (ETPA) would let a fluorophore absorb entangled pairs far more efficiently than classical pairs, but measured bounds lie orders of magnitude below the proposed enhancements~\cite{parzuchowski2021setting}, so Table~\ref{tab:census} lists its Advantaged utility as proposed. Imaging with undetected photons detects only the shorter-wavelength partner photon, so the method avoids the thermal background that limits infrared detectors~\cite{ma2023eliminating}, and it now images at mid-infrared wavelengths of 6 to 10\,$\mu$m with
0.3\,mm resolution on test objects~\cite{kornienko2026widefield}. Bright
classical beams with a phase-sensitive cross-correlation reproduce the same image
transfer~\cite{shapiro2015classical}, so any advantage comes from low probe flux, and
Table~\ref{tab:census} proposes it as Advantaged.

Many optical measurements read the quantized levels of molecules with classical light. Fluorescence~\cite{lichtman2005fluorescence} and two-photon microscopy~\cite{denk1990two} count photons emitted from electronic transitions, and Raman spectroscopy reads vibrational transitions~\cite{freudiger2008label}. Each is Q0, because its outcome depends only on transitions of the molecule. An optical frequency comb is a classical light source whose teeth are the phase-locked modes of one oscillator, and cavity-enhanced comb spectroscopy reads many molecular absorption lines at once. Comb spectroscopy is Q0, since each line it reads is a rovibrational transition of the molecule. Applied to human breath, it identified several trace
species in one measurement~\cite{thorpe2008cavity}. Its utility is Complementary to
mass spectrometry, and its route to the clinic is screening rather than imaging.

\subsection{Radiological Methods}
\label{sec:radiological}
PET detects the two 511\,keV gamma photons that leave each positron annihilation in opposite directions, and their coincidence places the annihilation on the line joining the two detectors. SPECT detects one gamma photon at a time and fixes its direction with a collimator, a lead plate with parallel holes. Fluorodeoxyglucose PET maps glucose uptake
across the body~\cite{phelps2000positron}. EXPLORER, the first total-body PET scanner, has a 194\,cm axial field of view and images the whole body at once. EXPLORER gave diagnostic images either from 25\,MBq or from acquisitions under 40\,s and
followed tracer kinetics in every organ in 1\,s frames~\cite{badawi2019first}. The scanner gains by collecting more of the photon pairs, and the measurement stays Q0. Its coincidences come from two photons emitted back to back by one annihilation, a correlation that two classical pulses could also produce. The two photons are also entangled in polarization, and a scanner that resolved their polarization correlation would make a Q2 measurement. Watts \textit{et al.} measured that correlation, and its loss after scattering, on a
two-detector demonstrator, and showed in simulation that a scanner using it could reject scattered and random
coincidences~\cite{watts2021photon}. Count statistics and radiation dose limit both methods (Table~\ref{tab:roadmap}). Limitations of fluorodeoxyglucose PET include the difficulty in discriminating elevated metabolism due to inflammation from tumor activity~\cite{pijl2021limitations}, and it leaves the downstream glucose metabolism unresolved.

Photon-counting CT replaces the energy-integrating detector of a conventional scanner
with one that counts each x-ray photon and bins it by energy. The first clinical system, tested in four participants at similar or lower radiation dose,
gave up to 47\% lower image noise or finer spatial resolution than a conventional scanner, and
added spectral contrast in a single scan~\cite{rajendran2022first}. That contrast comes from photoelectric absorption at the K edge of a contrast agent such as iodine, a quantized core level, so the method is Q0. Photon-counting CT is Advantaged, because counting and binning each photon gives a better image at equal or lower radiation dose.

\subsection{From Sensing to Control}
\label{sec:qcontrol}
The radical-pair experiments of Sec.~\ref{sec:radicalpairs} read out and drive spin dynamics inside a cell. Resonant radio waves changed the singlet--triplet mixing, and the fluorescence intensity shifted at the same resonance. The RF field controls a photochemical yield. The pair recombines from the singlet or the triplet state, and the two routes give different products.
The photon that drives the resonance carries an energy orders of magnitude below
$k_{\mathrm{B}}T$, so it cannot push the reaction over any barrier; it changes the spin state from which the pair recombines. The energy argument that Meister made against magnetic control of ion
channels through ferritin~\cite{meister2016physical} therefore does not apply to a radical pair. A field changes the product ratio only while the pair is coherent, and in the purified protein the pair stayed coherent for longer than four nanoseconds~\cite{burd2026magnetic}. Nothing downstream of the yield of an engineered pair has yet been shown to respond to the RF field.

 An applied field shifts the singlet-triplet balance of the pair, and with it the ratio of the products, so a field could change the rate at which a protein enters its signaling state. The closest result so far comes from the wild-type LOV2 domain of oat phototropin~1 (AsLOV2), whose signaling state is a flavin--cysteine adduct. A static field of 650\,mT changed the rate of adduct formation by about 7\%, but the conformational change and the cellular response that follow adduct formation were not measured~\cite{salvia2026quantum}. Burd \textit{et al.} name gene expression and neuronal activity as targets of RF control but do not propose a circuit~\cite{burd2026magnetic}. One candidate is a radical-pair protein whose yield of reactive oxygen species drives a redox-sensitive promoter, so that a magnetic field would turn on a gene. Each part of such a circuit has been demonstrated on its own, but never together in one organism. The first result of that kind
is the milestone Sec.~\ref{sec:roadmap} sets for five to ten years.

\section{Inherent Quantum Effects in Biology}
\label{sec:qbiology}

Claims that biology uses quantum mechanics are often cited together as though they stood on the same footing. We sort them into tiers by the standing of the evidence. An \emph{established} effect has replicated phenomenology and a confirmed quantum mechanism. For a \emph{contested} effect, results point both ways, either on the mechanism or on whether the effect operates in a living organism. An \emph{emerging} effect has been observed but not yet reproduced or refuted in a published study, and no mechanism for it is confirmed. A \emph{speculative} effect has a proposed mechanism and a test that could detect it, but it has not been observed. For each claim we name a measurement, made with the platforms of Sec.~\ref{sec:platforms}, that could confirm or refute the claim. In Fig.~\ref{fig:decoherence} (middle), each claim that depends on a coherence time is placed at that time and marked by its tier.

A quantum mechanism can explain a measured signal even when the organism's physiology does not depend on the mechanism. A claim that the organism uses a quantum effect therefore needs its own test, in which an experiment perturbs the quantum contribution and measures the biological outcome.

\subsection{Tunneling and Kinetic Isotope Effects}
\label{sec:tunneling}
The kinetic isotope effect (KIE) of a hydrogen transfer is the ratio of its rate with hydrogen to its rate with deuterium. The lower zero-point energy of deuterium raises the effective barrier, and this effect alone limits the KIE at room temperature to about 7, the semiclassical limit~\cite{klinman2013hydrogen}. The larger mass of deuterium also lowers the probability of tunneling through the barrier, so a KIE far above the semiclassical limit indicates tunneling. Adenosylcobalamin-dependent enzymes and soybean lipoxygenase exceed the limit by a wide margin, and the oxidative deamination of tryptamine by aromatic amine
dehydrogenase has a KIE of $55 \pm 6$~\cite{masgrau2006atomic}. Anomalous temperature dependence
and Arrhenius prefactor ratios accompany the large KIEs, and tunneling models reproduce
the KIEs, the temperature dependence, and the prefactor ratios together. Proton tunneling therefore contributes to enzyme reaction rates at physiological temperature. Whether enzymes evolved to enhance tunneling, for example through donor-acceptor compression dynamics, is an open question. Pudney \textit{et al.} measured the KIE of single molecules of a purified enzyme,
pentaerythritol tetranitrate reductase, by single-molecule fluorescence~\cite{pudney2013enzymatic}.
Inside a living cell the same measurement would separate the ensemble average from the dynamics of individual proteins
under physiological conditions.

\subsection{Electron Transfer}
\label{sec:electrontransfer}
Electrons tunnel between redox cofactors in respiration, in photosynthetic charge
separation, and in many enzymes~\cite{gray2005long,moser1992nature}. In the nonadiabatic limit, Marcus theory gives a rate proportional to $|H_{\mathrm{DA}}|^{2}$, the square of the electronic coupling between donor and acceptor, times a Franck--Condon factor set by the reorganization energy and the reaction free energy~\cite{marcus1985electron,skourtis2010fluctuations}. The coupling is the tunneling matrix element, and in proteins the maximal rate falls about tenfold for every 1.7\,\AA\ of edge-to-edge distance between the cofactors~\cite{moser1992nature}. Pathway models attribute departures from that average to the bonds and contacts of the intervening protein~\cite{beratan1991protein}.
Where several pathways contribute, their couplings add with phases and can interfere~\cite{prytkova2007coupling}.
The semiclassical Marcus rate treats the nuclei classically. Nuclear tunneling raises the rate above the Marcus value at low temperature, protein fluctuations can gate the transfer, and strong donor--acceptor coupling makes the transfer adiabatic, so the rate no longer scales as $|H_{\mathrm{DA}}|^{2}$~\cite{skourtis2010fluctuations}.

Because the tunneling rate falls about tenfold for every 1.7\,\AA, a single tunneling step is fast only across short gaps between cofactors. Over longer distances electrons hop through intermediate cofactors, and multiheme cytochromes and microbial filaments conduct electrons over tens of nanometers to micrometers~\cite{burton2025electron}. A chain of local tunneling steps can follow
incoherent rate equations, so an electron need not stay coherent over the whole distance it travels. Whether coherence
between distant electronic states lasts long enough to change a biological rate is an open question. Measurements of the rate against distance, temperature, and driving force read transitions between quantized states, so they are Q0. To claim coherent transport, an experiment therefore also needs an observable that depends on the phase of an electronic superposition.

Electron transfer through chiral molecules can favor one spin, an effect called
CISS~\cite{naaman2022chiral}. Spin polarization has been
reported in DNA, peptides, and proteins~\cite{naaman2022chiral}. Eckvahl \textit{et al.} observed it in isolated donor-bridge-acceptor molecules, aligned and frozen in a liquid crystal at 85\,K, without an electrode or substrate~\cite{eckvahl2023direct}. It has been established that CISS can only occur when the electron couples to additional degrees of freedom such as nuclear vibrations, that is, when it is an open system~\cite{VittmannKL22,vittmann2023spin}. Interactions with an interface, either a surface or a localized spin, may be a relevant ingredient~\cite{SarkarSM25}. Calculations
that include spin-orbit coupling predict polarizations smaller than those measured, by up to
several orders of magnitude~\cite{evers2022theory,nuomin2026theories}, so no theory yet accounts for the size of the effect. Spin selectivity has been measured in electron transfer in photosystem~I~\cite{carmeli2014spin}, but no measurement has yet looked for CISS during electron transfer in a living cell. A spin probe beside a redox protein could read the spin polarization during electron transfer.

\subsection{Energy Transfer}
\label{sec:energytransfer}
Two-dimensional electronic spectroscopy (2DES) prepares electronic coherences with a
sequence of phase-locked femtosecond pulses, lets them evolve over controlled delays, and
records the phase of the emitted field against a reference. Its signal oscillates with the waiting time between pulses as a superposition in the sample evolves, so 2DES is Q1 although the light is classical~\cite{mukamel2000multidimensional,jha2026quantum}. 2DES reads the coherence of the complex itself, so probe and target coincide (Sec.~\ref{sec:probetarget}), and we treat it here as a test of a claim about the complex. Most such measurements average over many complexes in solution. 2DES has also followed the flow of excitation energy from the antenna to the reaction center in living purple bacteria~\cite{dahlberg2017mapping}, but that is still an ensemble measurement; single light-harvesting complexes have been studied by Hildner \textit{et al.}~\cite{hildner2013quantum}.
The Fenna--Matthews--Olson (FMO) pigment-protein complex passes excitation energy from the chlorosome antenna to the reaction center of
green sulfur bacteria~\cite{blankenship2002molecular}. In FMO, 2DES showed long-lived oscillations in its response~\cite{engel2007evidence}, first attributed to
electronic coherence between exciton transfer pathways, an interpretation since
revised. The oscillations arise largely from vibrational and mixed electron-vibrational
(vibronic) motion, and purely electronic coherence decays within tens of femtoseconds at
physiological temperature~\cite{cao2020quantum}. Calculations and spectra agree that electronic, vibrational, and vibronic dynamics shape the measured signal. Theory predicts that dephasing can also assist transport, a mechanism called environment-assisted quantum transport (ENAQT)~\cite{plenio2008dephasing,rebentrost2009environment}. No experiment has measured its contribution to the efficiency of a natural complex under physiological conditions. Theorists disagree on whether vibronic coherence raises the transfer efficiency in the organism. Full microscopic simulations find persistent quantum effects
under physiological conditions~\cite{LorenzoniLJ25}, while semiclassical treatments
with classical nuclei reproduce the same energy funnel. The two camps agree on the measured spectra and disagree on the minimal theory that explains the spectra.
Single-complex measurements separate the disorder between complexes from the dephasing within one~\cite{hildner2013quantum}, but to test the functional claim, an experiment must measure the transfer yield while it perturbs the coherence. Charge separation adds a further dimension. In organic photovoltaics there is strong evidence that charge separation is a coherent process~\cite{gelinas2014ultrafast,falke2014coherent} that makes use of vibrational motion~\cite{desio2016tracking,somoza2023driving}. Similar effects may play a role in biological charge separation, but this has not been proven experimentally. CISS has also been proposed to assist charge separation by slowing back transfer~\cite{luo2021chiral}, but a re-analysis of published ESR spectra of photosynthetic reaction centers found no significant CISS contribution~\cite{ren2023conditions}.

\subsection{Radical Pair Chemistry}
\label{sec:rpm}
A radical pair (Sec.~\ref{sec:radicalpairs}) makes photochemistry magnetosensitive. \textit{In vitro}, millitesla-scale fields change radical-pair reaction yields in
cryptochrome~\cite{maeda2012magnetically} and in other
flavoproteins~\cite{meng2026optically}. The contested claim is biological, that cryptochrome RPM
underlies avian magnetoreception at the 50\,$\mu$T strength of the Earth's field.
Cryptochrome 4a from a migratory songbird is more magnetically sensitive \textit{in vitro} than
homologs from non-migratory species~\cite{xu2021magnetic}, but the demonstrations are at millitesla fields, tens to hundreds of times the
geomagnetic field, and no cryptochrome has been shown to respond at Earth strength~\cite{hore2016radical}, although a synthetic
carotenoid--porphyrin--fullerene radical pair responds to fields of 50\,$\mu$T and
below at low temperature~\cite{maeda2008chemical}. The flavin is one radical of the pair, and studies disagree on whether its partner is tryptophan, superoxide, or an unidentified species~\cite{hore2016radical}. The \textit{in vivo} evidence is behavioral. Weak RF fields reproducibly disorient migratory birds~\cite{ritz2004resonance,engels2014anthropogenic}, and insects and mammals also show magnetic responses. In \textit{Drosophila} a light-dependent magnetic response
requires cryptochrome~\cite{gegear2008cryptochrome}, though the part of the protein
required is not its flavin-binding domain, so a radical pair in the flavin cannot by itself explain the response~\cite{bradlaugh2023essential}. Wood mice orient their nests along the north--south axis and shift to east--west under weak RF fields~\cite{malkemper2015magnetoreception}, and the receptor in mammals is
unidentified, since mammalian cryptochromes bind flavin weakly if at
all~\cite{kutta2017vertebrate}. Instruments that can test the hypothesis now exist. ODMR reads radical-pair spin states in purified flavoproteins~\cite{meng2026optically}, and the magnetic-field response of a fluorescent protein has been traced to its radical-pair mechanism~\cite{xiang2025mechanism}. In living systems, the spin resonance of an engineered flavoprotein has been detected in single bacteria~\cite{abrahams2026quantum}, and RF fields have changed radical-pair chemistry in a nematode~\cite{burd2026magnetic}. Section~\ref{sec:platforms} treats these as platforms.
How a change in cryptochrome's yield becomes a cellular signal is an open question. Applied to native cryptochrome in a receptor cell at Earth-strength field, these instruments could measure the spin dynamics while an electrical or optical recording of the same cell looks for its response.

\subsection{Nuclear Spin and Isotope Effects on Physiology}
\label{sec:isotopes}
Isotopes can affect physiology through their mass and possibly through their nuclear spin. Mass changes a rate through zero-point energy and tunneling (Sec.~\ref{sec:tunneling}), and spin through the radical pair (Sec.~\ref{sec:rpm}) among other routes. Enzymes and transporters discriminate between light and heavy
isotopes of an element by mass, so the natural isotope composition of a tissue reflects its metabolic history. Calcium isotope ratios in blood and urine are in commercial use
for the diagnosis of bone loss and osteoporosis~\cite{eisenhauer2019calcium}, and
copper, zinc, iron, and sulfur isotope ratios shift in cancer, in Wilson's disease, and
in neurodegeneration~\cite{albarede2016medical,tea2021stable}. These are kinetic isotope
effects at natural abundance, read by mass spectrometry, and they belong with the
classical baselines of Sec.~\ref{sec:classical}. A nuclear-spin experiment therefore has to show that the mass difference between its isotopes cannot account for the measured effect.

Xenon, magnesium, and lithium have each been tested in this way. The stable xenon isotopes from 129 to 134 differ in mass by less than 4\%, yet those with nonzero nuclear spin are about 30\% less potent as anesthetics in mice than the spin-zero ones, with median effective doses (ED$_{50}$) for loss of the righting reflex, in percent of one atmosphere, of 99\% and 105\% for $^{131}$Xe and $^{129}$Xe against 70\% and 72\% for $^{132}$Xe and $^{134}$Xe~\cite{li2018nuclear}. This experiment has not been independently reproduced. In Drosophila, E.~Daplan found no isotope difference above noise~\cite{daplan2026thesis}. The magnesium isotopes $^{25}$Mg and $^{26}$Mg differ in mass by 4\%. In a cell-free assay that controlled for isotope mass and temperature, $^{25}$Mg (nuclear spin 5/2) and a 3\,mT field together shifted tubulin polymerization relative to spin-zero $^{26}$Mg and natural-abundance magnesium, and a radical-pair model reproduces both dependences~\cite{zadehhaghighi2026tubulin}. Its authors describe it as the first joint observation of weak-field and isotope effects in a biologically relevant chemical system consistent with a radical-pair model. An earlier report of a $^{25}$Mg effect on ATP production by creatine kinase was not reproduced by Crotty \textit{et al.}~\cite{crotty2012reexamination}. Lithium-6 and lithium-7, with nuclear spins 1 and 3/2, produce large and opposite effects on synaptic transmission in rat hippocampal slices at a lithium concentration of 20\,mM, more than ten times the therapeutic serum level~\cite{esmaeilpour2025giant}, and $^{6}$Li suppresses ketamine-induced hyperactivity in rats for longer than $^{7}$Li~\cite{ettenberg2020differential}. The standard account of lithium action through glycogen synthase kinase 3$\beta$ predicts the same effect for both isotopes~\cite{livingstone2023search}. But $^{6}$Li is 14\% lighter than $^{7}$Li and diffuses faster, and these experiments have not excluded a mass effect on transport.

None of the three effects has a confirmed mechanism. We class the xenon and lithium effects as emerging, and the magnesium effects as contested, because the creatine kinase result was not reproduced. Human clinical data are absent. Lithium has no stable spin-zero isotope, so its two isotopes differ in both spin and mass. A spin effect that acts through radical pairs would change with an applied magnetic field, and a mass effect would not. Synaptic recording with each isotope at a therapeutic lithium concentration, with and without such a field, would therefore test whether a neuron uses nuclear spin.

Spin can also act through mechanisms other than a radical pair.  A nucleus with spin above 1/2 carries a
quadrupole moment, which $^{131}$Xe has and $^{129}$Xe does not, so the xenon isotopes
differ in more than their spin. And a nucleus inside a protein is a dressed object,
whose coupling to the surrounding degrees of freedom can enhance or suppress its effect
on the reaction. Which of these operates in the xenon, lithium, and magnesium
observations is an open question.

\subsection{Further Proposals as Sensing Targets}
\label{sec:speculative}
Fisher proposed that entangled $^{31}$P nuclear spins in Posner clusters, Ca$_9$(PO$_4$)$_6$,
could carry quantum information between neurons. Under the cluster's threefold
rotation, exchange symmetry ties the nuclear spin states to the rotational states, as in
ortho- and para-hydrogen, and he argued that states of zero total spin are nearly immune to
decoherence~\cite{fisher2015quantum}. He estimated that the entanglement could last for hours or longer. Player and Hore derived an upper bound of 37 minutes on
its lifetime under idealized physiological conditions, from the dipolar and scalar couplings
within the cluster, and argued that relaxation is likely much faster~\cite{player2018posner}.
The deciding quantity is the $^{31}$P spin relaxation of Posner clusters in a physiological
medium, measurable first by NMR in solution and then at the scale of a cell. Whether molecular symmetry protects nuclear spin states in biochemical and living systems is an open question (Sec.~\ref{sec:oqsproblems}).

Turin proposed that an olfactory receptor detects the vibrations of an odorant. In his mechanism an electron tunnels across the receptor only when it can lose energy by exciting a vibration of the bound odorant~\cite{turin1996spectroscopic}. Replacing hydrogen with deuterium lowers these vibrational frequencies while leaving the shape of the odorant nearly unchanged, so isotope substitution tests the theory. In behavioral tests, fruit flies distinguish an odorant from its deuterated form~\cite{franco2011molecular}. Human and mouse olfactory receptors expressed in cultured cells respond equally to the two forms~\cite{block2015implausibility}. The two results disagree, and neither experiment measured the proposed electron transfer, so we class the vibrational theory as contested. The direct test is a measurement of electron transfer through a single receptor bound first to an odorant and then to its deuterated form.

Vaziri and Plenio proposed that the selectivity filter of an ion channel may hold quantum
coherence that affects selection and conduction. Their test is a set of resonances in the
ionic current when a time-dependent electric field drives the channel~\cite{vaziri2010quantum}. Experiments thus far have not been able to identify an effect. Microtubule architectures hold more than $10^{5}$
tryptophan transition dipoles in ordered arrays. Babcock \textit{et al.} predicted strongly superradiant
ultraviolet states in such arrays that persist in the presence of disorder, and measured an enhanced
fluorescence quantum yield in tubulin structures in agreement with the
prediction~\cite{babcock2024ultraviolet}. No experiment has yet looked for a function of the collective states in a cell. We class the superradiance as emerging and a biological function for it as speculative.

Vision gives a test at the level of the whole organism. People see single photons with a probability above chance~\cite{tinsley2016direct}, and Dodel
\textit{et al.} proposed that a human observer could certify nonclassical light in a few tens
of hours of trials, with the observer's rod photoreceptors as the detectors of a Q2 measurement~\cite{dodel2017proposal}.

\subsection{Living Matter as a Laboratory for Open Quantum Systems}
\label{sec:oqs}

Everywhere else in this Roadmap the cell's bath destroys a probe's coherence, and the window of Fig.~\ref{fig:decoherence} is the time a probe stays coherent in the cell. A probe that records its own decoherence measures the bath instead, and in a cell the bath is set by the local chemistry. NV relaxometry already works this way (Sec.~\ref{sec:magnetometry}): its relaxation rate reports radical concentration or, through a pH-responsive surface, acidity. Such a measurement returns one number, the noise
power at the single frequency set by the probe's level splitting.

Driving the probe turns that number into a spectrum. A dynamical-decoupling sequence acts
as a filter whose passband is set by the pulse spacing, so sweeping the spacing maps the
noise spectral density across decades of frequency. The sequences that extend the protein spin qubit's coherence~\cite{feder2025fluorescent} would therefore also measure its surroundings.

Many if not all of the suggested quantum biological effects use both quantum dynamics and environmental noise~\cite{huelga2013vibrations}. This holds for exciton and electron transport, magnetoreception, olfaction, and CISS~\cite{VittmannKL22}; it may not be the case for Fisher's proposal. The reciprocal claim is that a living cell is an open quantum system worth a theorist's attention. Its bath cannot be engineered away, and it sits at 310\,K. Its spectral density is peaked rather than smooth, because protein vibrational modes couple strongly at particular frequencies, and in this regime a Lindblad description fails~\cite{keeling2026process,cao2020quantum}.

For a spin probe at a few gigahertz, $\hbar\omega/k_{\mathrm{B}}T$ is below $10^{-3}$ at 310\,K, and a bath of many weakly coupled modes acts on the probe as classical noise with memory. Nuclear spins coupled strongly to the probe, and vibrations coupled to its electronic transitions, act on it quantum mechanically. A large number of numerically exact methods treat biomolecular open systems with highly structured spectral densities, starting with the hierarchical equations of motion (HEOM), the time-evolving density operator with orthogonal polynomials algorithm (TEDOPA), dissipation-assisted matrix product factorization (DAMPF), the multiconfiguration time-dependent Hartree method (MCTDH) and, lately, time-evolving matrix product operators (TEMPO)~\cite{lacroix2026tensor}. Process tensor methods among them represent the environment's influence as a tensor network and separate it from the controls and measurements applied to the probe, and their developers name energy transfer in biological complexes as a target~\cite{keeling2026process}.

The
magnetic-field effect of MagLOV weakens as a paramagnetic contrast agent is added, as spin relaxation predicts~\cite{abrahams2026quantum}. The engineered protein therefore reports its own spin environment, as a nanodiamond does, so far only in purified protein. A probe expressed inside a cell and driven from outside would give a biologist a chemical readout and a theorist a test case from the same bath spectrum.

\section{Open Problems}
\label{sec:openproblems}
The authors pose 32 open problems, grouped in seven areas, from neuroscience, metabolism, and pathological processes and treatment, through cell and molecular biophysics and the measurement and control of biomolecules, to quantum biology and open quantum systems in living matter.

\subsection{Neuroscience}
\label{sec:neuroscience}
\paragraph{How many neural sources can magnetometers outside the head resolve?}
In cryogenic MEG the sensors are fixed in a dewar, and the subject must keep still. OPMs sit
on the scalp and let the subject move~\cite{boto2018moving}. The field outside the head does not determine the currents inside
it uniquely, and some currents produce no field outside the head at all~\cite{hamalainen1993magnetoencephalography}. Sensors placed closer to the sources record more information about the currents~\cite{zhdanov2023minimum}. How many independent sources can an array of
given sensitivity, number, and standoff resolve? Intracranial recordings in the same patients
would test the reconstructed sources.

\paragraph{Can a single action potential be read from outside the head?}
An NV ensemble read single action potentials from an excised giant axon (Sec.~\ref{sec:further}). From outside the head the task is far harder.
An action potential drives current in opposite directions along the axon, so its field falls
off faster with distance than that of the dendritic currents MEG
records~\cite{hamalainen1993magnetoencephalography}, and it overlaps the fields of neighboring
neurons. Even the dendritic current dipole of one pyramidal neuron, of order 0.2 to 1\,pA\,m~\cite{murakami2006contributions}, gives 0.02 to 0.1\,fT at 3\,cm, three to four orders of magnitude below the noise of a commercial OPM over a kilohertz bandwidth. Is one action potential readable through the skull in principle, once sensor noise,
the thermal noise of tissue, and the activity of other neurons are counted, and what array of
quantum sensors would come closest?

\paragraph{Can a quantum sensor close a loop with the brain?}
A brain-computer interface has to read and act within tens of milliseconds
(Sec.~\ref{sec:further}). Hwang \textit{et al.} name autonomous closed-loop neuromodulation as an
open engineering problem and point to on-chip, event-based processing for low
latency~\cite{hwang2026role}. Khan \textit{et al.} describe quantum computational sensors, which
compute on the quantum states a sensor produces and return a function of the signal, such as a
detection decision, instead of the signal itself~\cite{khan2025quantum}. Neural activity is sparse in time, so a sensor that reports only when and where spikes occur needs fewer measurements than one that records the whole field. What array of quantum sensors would come closest to closing the loop?

\paragraph{Can a quantum microscope follow information flow through a neural network?}
Electrode arrays record activity at fixed sites, calcium imaging reports electrical activity indirectly, and voltage indicators trade speed against sensitivity and phototoxicity. A quantum diamond microscope images the magnetic field of neuronal currents without a label or contact. NV sensors have detected action potentials from excised giant axons of a marine worm and a squid, and through the intact worm~\cite{barry2016optical}. From the measured field, the microscope obtains the magnitude and direction of the axial current. Voltage imaging reports membrane voltage instead. NV centers read through their charge state rather than their spin have imaged applied voltages at amplitudes and timescales close to those of neuronal signals~\cite{mccloskey2022diamond}, but report voltage and not current. Could such a microscope follow individual action potentials across a two-dimensional culture, resolving neighboring neurons whose currents are far smaller than those of a giant axon, and show how the flow changes in models of disease and under treatment?

\paragraph{Can a quantum sensor on an implanted probe read brain chemistry in real time?}
After acute brain injury, metabolic failure and excitotoxicity signal impending tissue death and influence recovery. Probes and electrodes are already placed in the brain of critically ill patients, at surgery, and during seizure monitoring, yet cerebral microdialysis and cerebrospinal fluid sampling report chemistry only after the sample is removed and assayed~\cite{chefer2009overview}. A quantum sensor mounted on such a probe could report a transmitter or a marker of tissue injury in real time. Can it outperform the enzyme-based and electrochemical sensors already used on implanted probes~\cite{wilson2005biosensors} in drift, selectivity, or the number of molecules read at once?

\subsection{Metabolism}
\label{sec:metabolism}
\paragraph{Does life make its own spin order?}
Nuclear spin order far above thermal equilibrium multiplies the magnetic resonance signal. In hyperpolarized MRI this order is prepared outside the body and decays within about a minute of injection (Sec.~\ref{sec:mr}). Inside a living system, one process is known to create such order. The radical pair in a photosynthetic reaction center polarizes nuclear spins under light, and NMR observes the polarization in intact bacterial cells~\cite{prakash2006photocidnp}. A biological source would compete with thermal polarization. At 3\,T a clinical scanner images about $7\times10^{14}$ polarized water protons per cubic millimeter, about $10^{8}$ to $10^{9}$ in a cell 10\,$\mu$m across. Animal tissue lacks photosynthetic reaction centers, but its flavoproteins and respiratory chain also form radical pairs. Does any process in an animal polarize nuclei through these radical pairs, and could a tissue be made to polarize its own nuclei where a scanner reads them? One candidate could be the CISS effect, which generates electron spin polarization via transport that could then be transferred to nuclear spins, although many details would have to be filled in to make this viable.

\paragraph{Does metabolism leave a magnetic isotope signature?}
A radical-pair reaction sorts nuclei by their spin and magnetic moment, independently of
mass. Photolysis of dibenzyl ketone enriches the recovered ketone in $^{13}$C, and related
reactions fractionate $^{17}$O and $^{33}$S~\cite{buchachenko2000recent}. Clinical mass spectrometry already reads mass-dependent isotope ratios in blood and urine
(Sec.~\ref{sec:isotopes}). Does any enzyme fractionate a magnetic isotope, and would that signature in tissue or body fluid reveal radical-pair chemistry without a
probe inside the cell?

\paragraph{What does a thermometer inside a cell measure?}
A thermometer reports an effective temperature of the degrees of freedom it couples to, and in a system driven out of equilibrium different degrees of freedom need not share one temperature. Inside a cell, ATP hydrolysis drives steady flows of energy and matter, and membranes and condensates divide the interior into compartments. Fluorescent and other thermometers have reported temperature differences across single cells, while Baffou \textit{et al.} estimated from heat conduction that the heat a cell produces raises its temperature by orders of magnitude less~\cite{baffou2014critique}. A nanodiamond reports the temperature of its own lattice~\cite{kucsko2013nanometre,sow2025high}, which equilibrates with its surroundings. Do two thermometers with different couplings, such as a nanodiamond lattice and a fluorescent molecule, agree at the same site in a living cell, once each is calibrated against pH, viscosity, and strain? Agreement would bound local departures from equilibrium, and disagreement beyond calibration would show that the degrees of freedom to which the two thermometers couple are out of equilibrium with each other.

\paragraph{Can a quantum sensor measure radical production at a single mitochondrion over time?}
Genetically encoded metabolite sensors and lifetime imaging of NAD(P)H report metabolic state averaged over a compartment~\cite{hung2011imaging,blacker2014separating}. NV relaxometry detects the magnetic noise of paramagnetic radicals at a nanodiamond's surface~\cite{perona2020nanodiamond}, and a genetically encoded spin probe could report at a chosen organelle. Could such a probe measure radical production near one mitochondrion with the time resolution of cytoskeletal remodeling, transport, or signaling? An experiment could then test whether local radical production precedes changes in these processes in the same cell.

\paragraph{Will single-cell metabolic NMR or MRI become possible?}
Hyperpolarization should eventually allow magnetic resonance on a single cell (Sec.~\ref{sec:mr}). Single-cell metabolic measurements would be of considerable interest to biomedical research, for example in cancer, where responses to treatment can be heterogeneous, and could shed entirely new light there.

\subsection{Pathological Processes and Treatment}
\label{sec:pathology}
\paragraph{Can protein spin qubit reporters detect a pathological process in an organ deep in the body?}
Inflammation, fibrosis, smooth-muscle contraction, and the protein states of neurodegeneration recur across diseases of many organs, and many of them run through protein phosphorylation. Fluorescent kinase reporters already detect such events in cultured cells~\cite{greenwald2018genetically}. A spin reporter would add to them only if its state in a deep organ could be read from outside the body. Optical readout of a protein spin qubit reaches only millimeters into tissue. Chemical exchange saturation transfer MRI detects phosphorylation of a genetically encoded substrate of protein kinase A, so far only in purified peptides and bacterial lysates~\cite{airan2012mri}. Which readout, magnetic resonance or another that passes through centimeters of tissue, could carry the signal of a spin reporter out of the lung, heart, liver, or kidney?

\paragraph{Can a quantum sensor detect early disease in exhaled breath?}
Exhaled volatile organic compounds reflect metabolism, inflammation, the microbiome, and oxidative stress, so a profile of their relative concentrations could flag cancer, metabolic disease, or autoimmune disease at an early stage~\cite{amann2014human}. Many of these molecules have rotational lines at terahertz frequencies, resolved when the sample is held at low pressure. In an alkali vapor excited by lasers to a Rydberg state, a terahertz field resonant with a transition to a neighboring Rydberg state is converted into optical fluorescence~\cite{wade2017real,downes2020full}, so a vapor cell could serve as a detector at those frequencies.  Mass spectrometry already detects breath compounds at parts per billion~\cite{amann2014human}, frequency-comb spectroscopy reads several species at once (Table~\ref{tab:census}), and breath tests have been limited more by reproducibility and clinical validation than by sensitivity~\cite{issitt2022volatile}. Such a detector responds only at the frequencies of its atomic transitions, and water vapor dominates the terahertz absorption of breath. An optogalvanic gas sensor based on Rydberg excitations has been demonstrated~\cite{schmidt2020optogalvanic}. Could it identify a disease profile that mass spectrometry and comb spectroscopy miss, or do so at a cost and size suited to the clinic?

\paragraph{Can a quantum sensor measure metabolites at the bedside?}
Most clinical chemistry is done on samples sent to a central laboratory, and the delay can harm critically ill patients whose state changes within hours. Finger-stick and then continuous glucose monitoring moved one analyte to the bedside~\cite{friedman2023use}. Nanodiamond quantum sensors have already enhanced the sensitivity of diagnostic tests for viral antigens, beyond that of gold nanoparticle tests~\cite{miller2020spin,decruz2025quantum}, and of amplification-free RNA detection~\cite{wang2026ultrasensitive}. Could a quantum sensor read other metabolites in blood or another body fluid at the bedside, and do better than the enzymatic and electrochemical sensors used there now in detection limit, drift, or the number of analytes read at once?

\paragraph{Can quantum effects be used to treat disease?}
Beyond radiotherapy, quantum effects have been used in diagnosis and not yet in treating patients. X-rays tuned to the iodine K edge, absorbed by iodine-loaded nanoparticles, broke DNA and destroyed tumor spheroids~\cite{higashi2021iodine}, a Q0 effect of the kind radiotherapy already uses. In patient-derived glioblastoma cells, an alternating electric field acting on gold nanoparticles that carry a zinc porphyrin and cytochrome c induced apoptosis, which the authors ascribe to electron tunneling between the two~\cite{jain2024wireless}. Neither has been tested in an animal. Tumor treating fields at 200\,kHz are already approved for glioblastoma~\cite{stupp2017effect}, and a quantum therapy would have to outperform tumor treating fields. A Q1 therapy could instead use radio waves to drive radical-pair spin dynamics, as has been done in a living animal (Sec.~\ref{sec:qcontrol}). Can a quantum-based treatment overcome the efficacy, delivery, and biocompatibility problems of bringing a nanomedicine to patients, and could it add to cancer vaccines~\cite{disis2026vaccines} and engineered immune cells?

\subsection{Cell and Molecular Biophysics}
\label{sec:singlemolbio}
\paragraph{How does crowding inside a cell change the structure and function of a protein?}
Most of what is known about protein structure, folding, and binding comes from purified protein in dilute solution. In a cell a protein works among other macromolecules, under local chemical conditions and mechanical fluctuations that can change its behavior. Many protein interactions are weak, cooperative, and dependent on shape, and therefore depend on the crowded environment of the cell~\cite{zhou2008macromolecular}. Fluorescence microscopy reports crowding averaged over a diffraction-limited volume, through the diffusion of labeled tracers or a FRET sensor~\cite{boersma2015sensor}. A nanodiamond reads the magnetic noise of nearby spins, which depends on their density and motion, and a spin probe the cell expresses could be fused to a chosen protein~\cite{feder2025fluorescent}. Which properties and trends measured in purified systems persist in a living cell, and which differ substantially? How can these probes be used to investigate how local conditions change a protein's conformation, binding, and activity?

\paragraph{How does crowding inside a cell change the structure and function of DNA?}
Just as with protein structure, much of what is known about DNA structure and interactions comes from studies of purified DNA in dilute solution. In a cell, DNA is subject to topological constraints, local chemical conditions, and interactions with surrounding macromolecules that can change its structure and accessibility. Single-molecule CLiC microscopy of the interactions between probe molecules and supercoiled DNA has shown that molecular crowding can enhance local DNA unwinding and even reverse the dependence of DNA accessibility on ionic strength~\cite{scott2019crowding}. Under the conditions studied, these changes were primarily attributable to environment-induced changes in DNA structure rather than the kinetics of binding to exposed sites. Flavin radical pairs have been placed on synthetic DNA to single-base precision and read optically~\cite{meng2026dna}, so a spin label on DNA could report its local surroundings through its relaxation, as a nanodiamond does. How do local variations in crowding, ionic strength, and mechanical constraints influence DNA structure and accessibility inside living cells? Can emerging microscopy and sensing techniques resolve these local environments and reveal how they regulate molecular processes such as transcription, replication, and repair?

\paragraph{Can quantum sensors show which motions of a protein govern its function?}
Time-resolved cryo-electron microscopy captures transient intermediates as frozen snapshots of an ensemble~\cite{banari2025advancing}, and single-molecule fluorescence and force spectroscopy are limited by labels, bleaching, tethers, and timescales~\cite{lerner2018toward,bustamante2021optical}. A classical optical nanocavity has followed single unlabeled ferritin molecules at 400\,ns resolution over minutes~\cite{sung2026submicrosecond}, a classical benchmark for any quantum sensor of protein motion. NV centers and molecular spin qubits can read the local field and nuclear spins at a chosen site, and plasmonic nanocavities have driven molecular vibrations by confining light~\cite{jakob2025optomechanical}. Could such tools manipulate protein motions as well as observe them, and establish which conformational fluctuations set the rates of folding, binding, and catalysis?

\paragraph{Could a spin sensor read the structure of a protein held under force?}
Force spectroscopy drives a single protein through its folding landscape but reads only its extension~\cite{martinezmartin2026evolving}. Shallow NV centers have detected the nuclear spins of single isotopically enriched proteins on diamond~\cite{lovchinsky2016nuclear}, reaching single nuclear spin sensitivity~\cite{MullerKC14}, and dipolar couplings have located 27 nuclear spins inside diamond~\cite{abobeih2019atomic}. No structure has yet been determined from one molecule this way~\cite{du2024single}. A sensor that only has to distinguish among a few known or modeled conformations by their predicted spin signatures, or one protein from a defined set~\cite{restrepoperez2018paving}, needs far less signal. The conformational model must then include labeling, sensor geometry, motion, and the applied force. The molecule must sit within a few nanometers of the sensor in water, and the signal must accumulate before the state changes, so stable or repeatedly prepared states come first. Could combined force and spin measurements show whether unfolding and refolding pass through the same structural intermediates~\cite{bryngelson1995funnels}?

\paragraph{Can a quantum sensor follow a biomineral as it forms?}
Shell, bone, teeth, and the guanine crystals that produce structural color grow under biological control, often through amorphous precursors and by the attachment of particles rather than ion by ion~\cite{deyoreo2015crystallization,gilbert2023biomineral}, and how organisms control which mineral and crystal form they make is largely unresolved~\cite{addadi2026biomineralization}. One biomineral in particular can be read directly by current quantum sensors. Magnetotactic bacteria grow chains of ferrimagnetic magnetite crystals, and NV magnetometry has imaged the stray field of these chains in living bacteria~\cite{lesage2013optical}. Could such imaging follow a crystal from nucleation to a stable single magnetic domain, and show whether the cell controls nucleation differently from synthetic magnetite growth?

\subsection{Measurement and Control of Biomolecules}
\label{sec:measurecontrol}
\paragraph{Can confinement hold a working biomolecule in the sensing volume of a quantum sensor?}
A protein free in solution crosses a 10\,nm sensing volume in about a microsecond at a diffusion coefficient of 50\,$\mu$m$^2$\,s$^{-1}$, while resolving a 1\,kHz linewidth requires about 0.3\,ms. A free protein therefore leaves the sensing volume long before a spectrum can be recorded. NV centers have read single tethered DNA molecules~\cite{shi2018single} and single proteins on a surface~\cite{lovchinsky2016nuclear}, and porous frameworks have been used to confine liquid samples for nanoscale NMR~\cite{liu2022using}. CLiC holds single molecules in view without tethering and can incorporate nanowell arrays with dimensions as small as tens of nanometers, fabricated using electron-beam lithography~\cite{leslie2010convex,berard2016formatting}. Can nanofluidic confinement of biomolecules in nanowell arrays with co-fabricated quantum sensors extend prior spin-sensitive measurements to freely diffusing, functional biomolecules? Confinement itself can influence the distribution of molecular conformational states~\cite{zhou2008macromolecular}, and devices with systematically increasing nanowell volumes can be fabricated to quantify, calibrate, and model these effects, as prior investigations using CLiC have shown. Combining optical measurements of biomolecule conformation and activity with measurements of the spin spectrum in such nanowell arrays would correlate molecular structure, spectral signatures, and function directly. Such experiments could be performed systematically as a function of confinement geometry (e.g., nanowell size), sensor configuration (e.g., a surface-enhanced Raman scattering (SERS) particle), solution conditions (e.g., crowding agents, pH, salt), and molecular species (e.g., protein, DNA, RNA).

\paragraph{Can quantum probes distinguish biological electric fields from interfacial electrochemistry?}
Shallow NV centers detect electric fields through Stark shifts of their spin levels, with an ambient AC sensitivity of 26\,mV\,$\mu$m$^{-1}$\,Hz$^{-1/2}$~\cite{qiu2022nanoscale}. In 150\,mM monovalent electrolyte the Debye length, the distance over which dissolved ions screen a charge, is about 0.8\,nm, so a field measured a few nanometers from a membrane depends on where the probe sits and on the surrounding dielectric boundaries. Electrolytes also change NV relaxation at the diamond surface~\cite{freire2023role}, and the charge-state fluorescence of nanodiamonds offers an optical route to voltage and ion concentration~\cite{voorhoeve2026ion}. Can coherent spin measurements separate a local biological field from changes in surface charge, ionic composition, temperature, and strain? A membrane and sensor at a defined spacing, with independently measured voltage and variable ionic strength, would test both the origin of the signal and whether it reports anything that patch clamp and voltage dyes do not.

\paragraph{Do photon correlations in Raman scattering report molecular dynamics in a cell?}
Raman spectroscopy reads molecular composition and vibrations in cells and tissue~\cite{shen2019raman}. Time-resolved correlations between Stokes and anti-Stokes photons, recorded with mode-selective detection, have revealed collective vibrational coherence in a molecular liquid~\cite{vento2023measurement}. A detected Stokes photon marks the creation of one quantum of vibration, and the delay to the correlated anti-Stokes photon follows how that vibration evolves. Can such correlations be measured in a crowded, absorbing biological sample at a light dose the sample tolerates (Sec.~\ref{sec:classical}), and do they report vibrational relaxation, molecular interactions, or structural dynamics that spontaneous and stimulated Raman miss?

\paragraph{Can a photonic environment change how a single molecule absorbs light and transfers energy?}
Single-molecule experiments at every resource level are limited by the absorption cross sections of the best organic and protein fluorophores and the $1/r^6$ distance dependence of F\"orster transfer, both properties of an emitter in free space. Photonic media with Weyl points are predicted to make resonant scattering cross sections diverge at a chosen frequency~\cite{zhou2017electromagnetic}, and periodically structured media to extend the range of dipole--dipole coupling~\cite{ying2019extended}. If absorption could be enhanced in the same way, a protein spin qubit could be initialized and read by ODMR at lower pump power and with less bleaching. Longer-range coupling could let FRET follow motion beyond about 10\,nm or couple distant spins. Can such structures be built at visible and near-infrared frequencies, in water, close enough to a biomolecule to change its absorption or energy transfer?

\paragraph{Can radio waves control a cell as light does in optogenetics?}
RF and static fields change radical-pair yields in proteins~\cite{abrahams2026quantum,burd2026magnetic,meng2026optically,salvia2026quantum} and in DNA~\cite{meng2026dna} at room temperature (Sec.~\ref{sec:qcontrol}), and a field gradient confines the effect to the region where the resonance condition holds. RF fields pass through centimeters of tissue, and visible light through only millimeters. In every experiment so far, however, light created the radical pair on which the field then acted, so light still limits the depth. Can a radical pair be formed in the dark, by endogenous redox chemistry, enzymatic electron transfer, or chemiluminescence, so that the field starts the process? And can a change of a few percent in a yield be amplified into a switch between distinct biochemical states, as a spin-based analog of optogenetics, ``spin genetics,'' would require?

\subsection{Quantum Biology}
\label{sec:qbproblems}
\paragraph{Does any quantum rate change a phenotype?}
Protons tunnel in enzyme hydrogen transfer (Sec.~\ref{sec:tunneling}). In an
open-quantum-systems model of the guanine-cytosine pair, tunneling contributes more than hopping
over the barrier to the formation of tautomers, which L\"owdin proposed as a source of point
mutations~\cite{lowdin1963proton,slocombe2022open}. An enzyme rate affects a trait only through
metabolism and its regulation, and a tautomer rate affects evolution only through mutations that
escape repair. Does any trait depend on a tunneling rate, and can natural selection act on a
quantum contribution to chemistry? An experiment that measures the KIE of one enzyme across species or directed-evolution variants, alongside the fitness of each organism, would test whether selection acts on a tunneling contribution.

\paragraph{Do the environment or CISS assist charge separation?} Charge separation in organic photovoltaics is a coherent process~\cite{gelinas2014ultrafast,falke2014coherent} that makes use of vibrational motion~\cite{desio2016tracking,somoza2023driving}, and CISS has been proposed to slow back transfer in radical pairs~\cite{luo2021chiral} (Sec.~\ref{sec:energytransfer}). Do the protein environment, CISS, or both assist charge separation in a photosynthetic reaction center?

\paragraph{What keeps a compass coherent at Earth strength?}
At 50\,$\mu$T an electron spin precesses once in about 0.7\,$\mu$s. Hiscock
\textit{et al.} showed that a radical pair coherent for longer than a few microseconds develops a
sharp feature in its response, a quantum needle, that could give a migratory bird its heading
precision~\cite{hiscock2016quantum}. For the protein radical pair of Burd \textit{et al.}, only a lower bound of 4\,ns is known, from
purified protein~\cite{burd2026magnetic}. If the
compass works, what protects its coherence in a protein at body temperature? The pair may couple to only a few nuclear spins. Symmetry may protect a subspace of its spin states. Recombination itself may help, if it acts on the pair as a continuous measurement (Sec.~\ref{sec:oqsproblems}). A
spin-resolved measurement on native cryptochrome in a receptor cell, with RF controls
(Sec.~\ref{sec:rpm}), could look for the needle itself. 

\paragraph{Is any biological sensor at a quantum limit?}
Berg and Purcell argued that a bacterium measures concentration close to the limit set by
the random arrival of molecules at its receptors~\cite{berg1977physics}, and Bialek and
Setayeshgar derived such limits for biochemical signaling in general~\cite{bialek2005physical}.
Both are classical limits, set by counting. For independent, memoryless dephasing, entanglement gains only a constant factor over the standard quantum limit (Sec.~\ref{sec:cap}). Under non-Markovian dephasing, entangled probes beat the scaling of the standard quantum limit, though not the Heisenberg limit~\cite{chin2012quantum}. Brady \textit{et al.} showed that entangled sensors estimate noise better than separable ones
only when the noise is correlated across them, and that for maximally correlated noise the
Fisher information grows as the square of the number of sensors instead of
linearly~\cite{brady2026correlated,wang2024exponential}. For noise correlations that fall off as a power of distance, Wang \textit{et al.} find an advantage that grows with the number of sensors when the fall-off is slow~\cite{wang2026entanglement}. Allen \textit{et al.} describe a coherent search, built on Grover's algorithm, that finds a weak signal of unknown frequency
with a quadratic speedup over checking frequencies one at a
time~\cite{allen2025quantum}. A retina or an olfactory epithelium combines the
outputs of many receptors that share one noisy environment. Are the correlations among the
receptors matched to the correlations in that noise, and would a gain from them need a quantum processor or only coherent dynamics? 

\paragraph{Does a photoreceptor respond to the photon statistics of light?}
Photoreceptors evolved under thermal sunlight, and rod cells respond differently to coherent and pseudothermal light of the same mean intensity, two classical states~\cite{sim2012measurement}. A human observer could in principle certify nonclassical light (Sec.~\ref{sec:speculative}). Squeezed light now probes living samples~\cite{casacio2021quantum,taylor2013biological}, and entangled light has imaged fixed tissue~\cite{zhang2024quantum}. Does a photoreceptor or a light-harvesting antenna respond differently to sub-Poissonian light than to classical light of the same flux and spectrum, and does a nonclassical probe of a light-sensitive cell perturb it as natural light would?

\subsection{Open Quantum Systems in Living Matter}
\label{sec:oqsproblems}
\paragraph{Is there an upper bound on spin coherence in a protein?}
Diamond holds a spin coherent because its lattice is stiff and nearly free of nuclear spins.
A protein is soft, wet, and dense with protons. Yet a purified fluorescent protein holds
coherence for 16\,$\mu$s at 80\,K under dynamical decoupling. Its spin-lattice relaxation, measured from 5 to 265\,K, fits the sum of a direct and a Raman phonon process,
and at room temperature its spin polarization is gone within 100\,ns~\cite{feder2025fluorescent}.
Chemists tune the coherence of synthetic molecular spin qubits through the host, the ligands, and
the nuclear spins nearby~\cite{wasielewski2020exploiting,bayliss2020optically}. Do the proton bath and the vibrational spectrum of a folded protein set an upper bound on
coherence at 310\,K? Has natural selection brought any protein close to that bound, and could directed evolution, selecting for coherence time, come closer than rational design? Symmetry offers another route to long-lived spin order. In solution NMR, nuclear spin order held in states of a different exchange symmetry lasts longer than $T_1$~\cite{carravetta2004long}, and Fisher proposed that phosphorus nuclear spins in Posner molecules are protected in such a subspace (Sec.~\ref{sec:speculative}). Which molecular symmetries protect a subspace of this kind in a cell, and for how long against collisions, binding, and the bath of Sec.~\ref{sec:oqs}?

\paragraph{What open-system theory fits a probe in a cell?}
For a Gaussian bath the spectral density determines the reduced dynamics of a probe, and
process-tensor methods compute the dynamics for any spectral density (Sec.~\ref{sec:oqs}). Beads bound to the cytoskeleton of a living cell move intermittently, subdiffusively at short times and superdiffusively at longer times~\cite{bursac2005cytoskeletal}, so the noise they sample need not be Gaussian. The cytoplasm of a living bacterium behaves like a glass when its metabolism
is halted~\cite{parry2014bacterial}, so the mechanical bath changes with the state of the cell. The flickering of
red-blood-cell membranes violates the fluctuation-dissipation relation, and Turlier \textit{et al.}
propose that metabolic activity drives the excess flickering~\cite{turlier2016equilibrium}. Does a spin probe record the same non-Gaussian, changing bath? What reduced description
replaces the spectral density for a bath of this kind, and how many correlation functions of a probe must be measured to fix that description? The bath of a living cell has a peaked spectrum and memory (Sec.~\ref{sec:oqs}). What is the best precision that a probe can reach in such a bath, and how close do relaxometry and dynamical decoupling come to that limit?

\paragraph{How does a radical-pair quantum spin state become a classical signal in a cell?}
A spin state in a radical pair becomes a reaction product, the product a concentration, and
the concentration a cellular response. Somewhere along that chain the quantum state is measured.
Models of radical-pair recombination add phenomenological rate terms to the master equation.
Jones and Hore treated recombination itself as a quantum measurement and obtained different rates
and a faster decay of singlet-triplet coherence~\cite{jones2010spin}, and Kominis derived a
master equation in which recombination acts as a continuous measurement with a quantum Zeno
effect~\cite{kominis2009quantum}. Jones and Hore expected the difference to be hard to separate
from other sources of decoherence. More
broadly, is the quantum-to-classical transition in biochemistry one step or a gradual loss, where
does it occur, and could a cell delay the transition?

\section{The Translation Challenge}
\label{sec:translation}
Most of the 27 quantum methods reviewed here have not yet reached patients. Those that have, among them MRI, positron emission tomography, and hyperpolarized xenon, took decades to get there, and the newer methods face the same physical, engineering, clinical, and regulatory barriers.

\subsection{Physics and Engineering Barriers}
\label{sec:physics-barriers}
A method has to be robust and simple to be actually useful in practice. Does it require highly trained and specialized personnel, or can it be operated by personnel without any understanding of physics? A device that requires a physics PhD to operate will not reach everyday clinical use, or even everyday use in biomedical research.

Biocompatibility is the problem of getting the probe to the target, keeping its response unchanged by the surrounding tissue, and leaving the target unchanged. A diamond nanoparticle has to be delivered, the cell treats it as a foreign body, and it is much larger than the molecules it senses. A genetically encoded probe is made by the cell, but its gene has to reach the right cells and be expressed at a usable level. Gene delivery is routine in culture and harder in an animal or a patient. A probe fused to a target protein is often about as large as the target itself, and producing the probe draws on the resources of the cell. Either can change the process the probe is meant to report. Neither route has been shown to leave a cell
unchanged over the hours a biological experiment runs.

Electron spins in or near living matter stay coherent for nanoseconds to milliseconds, and hyperpolarized nuclear spins keep their polarization for about a minute (Fig.~\ref{fig:decoherence}). The biological processes they could report run from microseconds to hours. One reading has to finish before the coherence or polarization is lost. A slower process is followed as a series of readings, and a signal too weak for one reading has to be averaged over many readings, which gives up time resolution. Feder \textit{et al.} drove the protein spin qubit coherently in cooled cells and detected its spin at room temperature~\cite{feder2025fluorescent}. Its coherence time at 37\,$^\circ$C in a living cell has not been reported.

Transduction runs both ways, into and out of the cell. On the way in, a spin state has to become a chemical or
electrical signal the cell responds to, which is the subject of
Sec.~\ref{sec:qcontrol}. On the way out, photons or a field have to carry information about the spin state to a detector outside the cell. The readout contrast of that step forces every genetically encoded probe in Table~\ref{tab:roadmap} to integrate over seconds.

A core facility or a clinic needs probes that vary little enough from batch to batch for one calibration to hold, read by an instrument it can buy and rely on from day to day. In diamond, dense NV ensembles grown by chemical vapor deposition carry paramagnetic
defects and strain that shorten coherence. NV centers within a few tens of nanometers of
the surface, close enough to sense a cell, suffer charge instabilities and surface noise.
Aslam \textit{et al.} name reproducible surface preparation as a challenge for biomedical use,
and note that millimeter vapor cells for OPMs lose sensitivity~\cite{aslam2023quantum}. A
genetically encoded probe varies in expression and maturation from cell to cell, but every copy that folds and matures is chemically identical, whereas NV centers differ from one another in depth, strain, and charge environment.

The magnetometers and spin probes of Sec.~\ref{sec:platforms} still rely on components built for physics laboratories. SQUIDs need cryogenic cooling and zero-field OPMs need magnetic shielding (Sec.~\ref{sec:magnetometry}). Optical power and heating limit the usable size of an NV ensemble, and a protein spin qubit photobleaches sooner at higher laser power~\cite{feder2025fluorescent}. Smaller, lower-power lasers and microwave and radio-frequency sources, integrated with the sensor and its electronics, would make these instruments compact enough to wear. A wearable sensor could then record weak physiological signals continuously, without an injected agent or a label.

\subsection{Clinical and Regulatory Barriers}
\label{sec:regulatory}
A quantum measurement tool reaches a patient as a drug, a biological product, a device, or a combination product. In the United States, an injected or inhaled agent is first given to people under an Investigational New Drug (IND) application, backed by preclinical pharmacology, pharmacokinetics, and toxicology. Clinical trials then test dose, safety, and efficacy, and the FDA approves the agent for a stated indication, as a drug through a new drug application or as a biological product through a biologics license application. A device substantially equivalent to a marketed device with the same intended use is cleared through a 510(k) notification, a novel device of low or moderate risk through a De Novo request, and a high-risk device through premarket approval. Clinical studies of a significant-risk device run under an Investigational Device Exemption. A product that combines an agent with a device is regulated as a combination product, with one FDA center leading the review. A wearable OPM array records the same signals as cleared SQUID magnetoencephalographs, so it could follow the 510(k) route, as an OPM magnetocardiograph did in 2019 against a SQUID predicate~\cite{fda2019cardioflux}. Hyperpolarized $^{129}$Xe was approved as a drug~\cite{fda2022xenoview}, and hyperpolarized [1-$^{13}$C]pyruvate remains investigational. A probe made by a patient's own cells would be regulated as a gene therapy, and no gene therapy has yet been approved for imaging or diagnosis~\cite{fdacgt}. Biocompatibility, toxicity, and fouling have to be addressed in a clinical probe from its first prototype. Pacemakers and deep brain stimulators give the FDA experience with implanted electromagnetic devices. A pre-submission meeting for a device, or a pre-IND meeting for an agent, tells developers which laboratory and animal tests the FDA expects before first use in people, and contract research organizations often run those tests. Even after approval, a measurement changes practice only if it changes a clinical decision, and only if Medicare and private insurers agree to pay for the test.

\subsection{Precedents for Translation}
\label{sec:timeline}
Nuclear magnetic resonance was demonstrated in 1946, the first magnetic resonance image
followed in 1973~\cite{lauterbur1973image}, and the FDA approved the first MRI systems between 1983 and 1985~\cite{krainak2023us}. The
interval from method to clinic was close to forty years, and from image to clinic
close to ten. Positron emission
tomography followed a similar course from the first tomographs to routine oncology
imaging~\cite{phelps2000positron}. Only one hyperpolarized method has reached the clinic so far. Mugler \textit{et al.} imaged the human lung with $^{129}$Xe hyperpolarized by optical pumping in 1997~\cite{mugler1997mr}, and the FDA approved hyperpolarized $^{129}$Xe for ventilation imaging in December 2022~\cite{fda2022xenoview}, twenty-five years from image to clinic. Dissolution dynamic nuclear polarization was reported in 2003~\cite{ardenkjaerlarsen2003increase}, the first patients were imaged a decade later~\cite{nelson2013metabolic}, and the method remains investigational. Parahydrogen-induced polarization was first introduced in 1986~\cite{BowersW86}, made versatile in 2015~\cite{ReineriBA15}, entered the preclinical market for animal studies in 2025, and is expected to progress toward human metabolic scans in 2027~\cite{blanchard2026quantum}. A wearable
magnetometer helmet recorded brain activity in 2018~\cite{boto2018moving}. OPM
magnetoencephalography has been compared with cryogenic MEG in children with epilepsy in
a prospective clinical study~\cite{feys2022onscalp}, and cleared SQUID systems give it a predicate. The protein spin qubit and engineered radical pairs were
demonstrated in cooled cells, living bacteria, and a living animal in 2025 and 2026. Neither has a predicate.
On these precedents, a probe expressed by a cell and read in the clinic is a
two-decade project. Section~\ref{sec:roadmap} sets its milestones on that timescale.

\section{Milestones}
\label{sec:roadmap}

\begin{table*}[t]
\caption{Next steps for the quantum sensing methods of Table~\ref{tab:roadmap}, one to twenty years away.}
\label{tab:milestones}
\begin{ruledtabular}
\footnotesize\setlength{\tabcolsep}{4pt}
\begin{tabular}{IL{1.60in}L{2.30in}L{2.30in}}
 & Method & Next step & Would enable\\
\hline
\rowcolor{bandq0}\ic{rad} & PET / SPECT & total-body PET in routine use & whole-body kinetics for every patient\\
\rowcolor{bandq0}\ic{rad} & Photon-counting CT & routine clinical use & quantitative spectral CT as standard\\
\rowcolor{bandq0}\ic{opt} & Trionic MoS$_2$ voltage imaging & intracellular without poration & intracellular voltage maps\\
\rowcolor{bandq0}\ic{opt} & Comb breath analysis & validated clinical panels & breath screening\\
\rowcolor{bandq1}\ic{mr} & NMR / MRI & portable scanners beyond the head & point-of-care body MRI\\
\rowcolor{bandq1}\ic{mag} & SQUID-MEG & sensors closer to the scalp & femtotesla noise floor at OPM standoff\\
\rowcolor{bandq1}\ic{mag} & OPMs & few mm; cleared clinical MEG & finer epilepsy maps\\
\rowcolor{bandq1}\ic{mr} & Hyperpolarized $^{13}$C MRI & few mm; human metabolic scans with parahydrogen polarization & metabolic flux in small lesions\\
\rowcolor{bandq1}\ic{mr} & Hyperpolarized NMR spect. & single cell & metabolite flux in one cell\\
\rowcolor{bandq1}\ic{mr} & $^{129}$Xe MRI & routine dissolved-phase imaging & regional gas exchange\\
\rowcolor{bandq1}\ic{mr} & $^{23}$Na MRI & independent replication; millisecond human scans & millisecond brain maps without hemodynamics\\
\rowcolor{bandq1}\ic{mr} & ZULF-NMR & $\mu$L; no prepolarizing magnet & $J$-spectra without a magnet\\
\rowcolor{bandq1}\ic{rp} & Engineered radical pairs & single pair & spin control of one protein\\
\rowcolor{bandq1}\ic{mag} & NV diamond & single protein in a cell & NMR of one protein in its own cell\\
\rowcolor{bandq1}\ic{hex} & Protein spin qubits & ensemble reporter at a chosen site; single protein & signaling events; fields at a named protein\\
\rowcolor{bandq2}\ic{single} & Antibunching counting & live cells & stoichiometry in live cells\\
\rowcolor{bandq2}\ic{sqz} & Squeezed-light microscopy & live cells at lower dose & longer live-cell Raman movies\\
\rowcolor{bandq2}\ic{sqz} & Squeezed-light particle tracking & mammalian cells; lower trap power & cytoplasmic rheology below damage\\
\rowcolor{bandq2}\ic{sqz} & Squeezed-light spectroscopy & cells or tissue & sub-shot-noise absorption\\
\rowcolor{bandq2}\ic{pair} & Imaging with undetected photons & 1\,$\mu$m; live cells & label-free chemical imaging\\
\rowcolor{bandq2}\ic{pair} & NOON imaging & $n>3$; cells & phase imaging below shot noise\\
\rowcolor{bandq2}\ic{mag} & Entangled magnetometry & measurement on cells or tissue & sub-projection-noise fields\\
\rowcolor{bandq2}\ic{pair} & Heralded-photon imaging & in vivo & imaging photosensitive tissue\\
\rowcolor{bandq2}\ic{pair} & Q-ISM & 50\,nm; live cells & low-dose super-resolution\\
\rowcolor{bandq2}\ic{pair} & ETPA & cross section settled & low-flux two-photon excitation\\
\rowcolor{bandq2}\ic{pair} & QOCT & in vivo & dispersion-free depth imaging\\
\rowcolor{bandq2}\ic{pair} & Entangled birefringence imaging & deeper tissue & contrast through scattering\\
\end{tabular}
\end{ruledtabular}
\end{table*}

Wearable magnetoencephalography and hyperpolarized $^{13}$C MRI have already worked in patients and now wait on a clearance for the helmet and clinical trials for the scan. Table~\ref{tab:milestones} lists the next step for each method of Table~\ref{tab:roadmap} and what that step would make possible, from point-of-care body MRI to NMR of one protein in its own cell. Inside cells, the protein spin qubit has been driven too, but only as an ensemble in cooled cells and far from the sensitivity needed to measure one protein. Squeezed and entangled light face a different limit. Scattering and absorption in a living sample degrade the squeezing or entanglement that the light carries. The milestones furthest from use are a cell switched by a magnetic field and a test of whether a neuron uses nuclear spin. Each experiment has to follow a spin change all the way to the cell's behavior.

An OPM helmet can reach the clinic through the 510(k) route of Sec.~\ref{sec:regulatory}, with a SQUID magnetoencephalograph as predicate. The manufacturer has to show equivalence to a device already on the market, not a new clinical benefit, so clearance could come within five years. A cleared helmet would bring magnetoencephalography to children and to patients who cannot keep still~\cite{boto2018moving}. In children with epilepsy, on-scalp OPMs recorded interictal discharges at 2.3 to 4.6 times the amplitude seen with cryogenic MEG~\cite{feys2022onscalp}. Hyperpolarized $^{13}$C MRI remains investigational. Parahydrogen polarization should give human metabolic scans in 2027 (Sec.~\ref{sec:timeline}). NV imaging should meanwhile spread through quantum biology laboratories. For each clinical method, adoption depends on a trial showing that the new measurement changes a diagnosis or a treatment decision (Sec.~\ref{sec:regulatory}).

The engineered radical pair, too, is measured today only as an ensemble. A protein qubit can be fused to a chosen protein or organelle (Sec.~\ref{sec:proteinqubits}), so the first milestone for it is an ensemble at one site that reports the magnetic field and magnetic noise there. Where a fluorescent indicator already reports the same quantity, as for radicals (Sec.~\ref{sec:magnetometry}), such an ensemble is Complementary or Advantaged. The ensemble is Privileged only for a quantity that no other method measures at that site, such as the local magnetic field. A single protein has to be measured when the copies differ from one another, when they change state out of step so that an average hides each trajectory, when only a few copies are present, or when the quantity varies within a few nanometers of the protein. The step from an ensemble to one protein, marked by the dashed arrows in Fig.~\ref{fig:roadmap}, is the first milestone for the engineered radical pair and the second for the protein qubit. Single-protein readout would confirm the Privileged rating that Table~\ref{tab:census} proposes for these two probes. For NV centers the equivalent milestone is NMR of one protein inside its own cell. Shallow NV centers have so far detected single proteins only on a diamond surface~\cite{lovchinsky2016nuclear}.

Measuring one protein needs far more sensitivity than any protein qubit has shown. Feder \textit{et al.} estimated a sensitivity of 5.11\,$\mu$T\,Hz$^{-1/2}$ at liquid-nitrogen temperature for about $7.7\times10^{8}$ molecules (Sec.~\ref{sec:proteinqubits}). Scaled to one protein by $\sqrt{N}$, that becomes about 0.14\,T\,Hz$^{-1/2}$. At that sensitivity, resolving the 7\,$\mu$T dipolar field of one electron spin 5\,nm away by double electron--electron resonance would take about twelve years. Photobleaching ends a measurement within 40 minutes at most, even at 4\,K~\cite{feder2025fluorescent}. The sensitivity per protein therefore has to improve at least 400-fold. At body temperature the required gain is larger still, because spin-lattice relaxation speeds up as the temperature rises and already removes the spin polarization within about 100\,ns at room temperature. If the sensitivity per protein improves by that factor, single-protein readout could follow within five to ten years.

Squeezed and entangled light improve on measurements that classical microscopes already make, but loss in the sample caps the improvement at a constant factor (Sec.~\ref{sec:light}). Their milestone is a measurement in living cells or tissue that no classical microscope matches at the same light dose. A squeezed-light Raman microscope comes closest, with a 35\% gain in signal-to-noise ratio at an illumination already set by photodamage~\cite{casacio2021quantum}. For entangled two-photon absorption even the size of the effect is in doubt (Sec.~\ref{sec:light}). Its cross section has to be pinned down before the method can be used at low flux.

The milestone for control is a cell whose behavior a magnetic field switches by changing a radical-pair yield. One design couples the reactive-oxygen yield of a radical-pair protein to a redox-sensitive promoter, so that the field would turn on a gene (Sec.~\ref{sec:qcontrol}). RF fields at the electron spin resonance have changed radical-pair chemistry in single bacteria and in a nematode~\cite{abrahams2026quantum,burd2026magnetic}. In cell cultures, RF fields at the Zeeman resonance have been reported to shift the ratio of superoxide to hydrogen peroxide and to raise the rates of respiration and glycolysis~\cite{usselman2016quantum}. No experiment has yet used a radical pair to switch a chosen gene or behavior. Such a test needs field-off and sham controls and a temperature measurement to rule out heating, and isotope substitution to show that the effect runs through the radical pair. Each part of the design has been demonstrated on its own (Sec.~\ref{sec:qcontrol}). Joining them in one cell is an engineering task that could be done within a decade.

Controlling a whole named pathway in a cell, beyond switching one gene, lies a decade or two away. Standard-of-care OPM magnetoencephalography is as distant, because it needs evidence that the measurement changes clinical decisions and agreement by insurers to pay for it (Sec.~\ref{sec:regulatory}). The question of whether a neuron uses nuclear spin (Sec.~\ref{sec:isotopes}) would take as long. If the test finds an isotope effect, that effect could have therapeutic consequences.

\section{Community and Standards}
\label{sec:collaboration}

\label{sec:training}
The people who will build the probes of Sec.~\ref{sec:platforms} do not yet exist as a
trained cohort. A physicist who can run a dynamical-decoupling sequence rarely knows how
to keep a cell line alive, and a cell biologist who can express a protein rarely knows what a spin echo measures.  Quantum engineering degree programs, which now run at the
master's and bachelor's level in several countries~\cite{asfaw2022building}, teach the
first skill set and almost none of the second, and biophysics programs teach the reverse.
A shared year would serve the field better than a new degree. For example, a quantum engineering student could spend a term in a wet laboratory, a biophysics student could spend a term at a spin-resonance bench, and both could take a joint course on open quantum systems in living
matter. A room-temperature NV experiment already runs in undergraduate teaching laboratories~\cite{sewani2020coherent}. If it were adapted to a living sample, it could bring quantum measurement into biology courses. One may wonder to what extent AI, properly used in interdisciplinary teaching, already lowers the barrier between the two skill sets, and how much further AI-run laboratories and other AI-enabled science will lower it. Groups that aim at the clinic should bring physician-scientists and translational researchers into their laboratory meetings and thesis committees. A radiologist reading hyperpolarized xenon images
needs to know what the dissolved-phase signal measures.

\label{sec:testbeds}
A shared testbed and an open database of coherence in living matter would shorten the
timelines of Sec.~\ref{sec:roadmap}. The testbed would be a facility where a biologist can bring a sample to an NV microscope, an
OPM array, or a spin-resonance stage without building one, on the model of the imaging
cores that made confocal and electron microscopy routine. Each in-cell measurement of $T_1$ or $T_2$, with its temperature, compartment, and probe, is a point on Fig.~\ref{fig:decoherence}, but these values now sit in separate supplementary files. A database of them that also recorded light dose and the other costs of Sec.~\ref{sec:cap} would show a newcomer which probes have been tried in which environments and how long their coherence lasted.

\label{sec:standards}
A biologist or clinician judging a quantum claim needs a common reporting standard. A claim of quantum sensing in biology should state the resource by Q0, Q1, or Q2, the method it is compared with, and the cost standard of Sec.~\ref{sec:cap} under which the comparison was made. Squeezed light field microscopy is a compressed-sensing method for
kilohertz volumetric imaging and does not prepare a squeezed state~\cite{wang2025kilohertz}.
The similarly named squeezed-light microscopy does prepare a squeezed state and is a Q2 method~\cite{casacio2021quantum}. Trionic
voltage sensing ``via quantum statistics'' reads voltage from the photoluminescence intensity of a MoS$_2$ monolayer. The statistics in its title are the Fermi--Dirac statistics of the electrons that form trions in the monolayer, so the measurement sits at Q0 with fluorescence~\cite{ren2025trionic}. Neither paper
actually overstates its result, but a reader who takes the names at face value would assign both
a higher quantum resource than they use.

\label{sec:cooperation}
Most of the demonstrations in this Roadmap came from university laboratories, but taking a demonstration to the clinic needs partners in industry and government. A wearable magnetometer needs a sensor
foundry, a genetically encoded probe needs a regulatory sponsor, and a hyperpolarizer
needs a supply chain. Companies already build hyperpolarizers (Sec.~\ref{sec:mr}). Nonfiction
Laboratories, founded to control protein therapeutics with engineered radical pairs and fields of about 10\,mT~\cite{nonfiction2026,marrogi2026fridge}. On the precedents of Sec.~\ref{sec:timeline}, an approved probe expressed by a patient's own cells is one to two decades away. We recommend shared reference samples, so that a sensitivity claimed in one laboratory can be reproduced in another; pre-competitive agreement on that reporting standard; and early involvement of clinicians who can judge whether a new measurement would change patient care.

\label{sec:brain}
Quantum and biomedical research programs have so far run in parallel. The
quantum initiatives fund sensors and count biology among their applications, and the
neuroscience and biomedical initiatives fund measurement of living systems and have begun
to name quantum technology among their priorities. In April 2026 the US National Institutes of Health posted Quantum Information Science and
Technologies for Biomedical Applications as a highlighted topic, with the BRAIN Initiative
among nine participating institutes, centers, and offices~\cite{nih2026quantumht}. Centers devoted to research at the intersection of quantum and the life sciences include the Centre of Quantum BioScience in Ulm, Germany (established 2014); the Center for Quantum Information and Quantum Biology (QIQB) in Osaka, Japan (2020); the NSF Quantum Leap Challenge Institute for Quantum Sensing for Biophysics and Bioengineering in Chicago, USA (2021); the Australian Research Council Centre of Excellence in Quantum Biotechnology (QUBIC) in Queensland, Australia (2023); the UK Quantum Biomedical Sensing Research Hub (Q-BIOMED) at University College London (UCL) and Cambridge (2024); and the Copenhagen Center for Biomedical Quantum Sensing (CBQS) in Denmark (2024). The Ulm, Chicago, Queensland, and UK centers together launched the qLIFE conference series in 2025~\cite{qlife2025}. Wellcome Leap's
Quantum for Bio program was set up to test whether quantum computing gives provable benefits for problems in
health and biology~\cite{wellcomeleap2026q4bio}.

\section{Conclusions}
\label{sec:conclusions}

Quantum sensors enable biologists and clinicians to make new measurements of living systems, from the inside of a cell to the patient. Wearable magnetometers record brain activity in freely moving subjects, and in children with epilepsy they detect interictal discharges at 2.3 to 4.6 times the amplitude of a cryogenic system. Hyperpolarized $^{13}$C MRI maps the conversion of injected pyruvate to lactate in a patient's tumor within a minute, and hyperpolarized xenon MRI maps gas exchange from the air spaces of the lung into the blood. A fluorescent protein expressed by human cells has been driven as a spin qubit in cooled cells. In living bacteria and in a nematode, radio waves at the electron spin resonance have changed the fluorescence of engineered radical pairs, so a protein that the cell makes itself can serve as a magnetic sensor. With the same probes, experimenters can test whether the chemistry of a living cell depends on spin coherence.

We assessed 27 quantum sensing methods by five aspects of the quantum measurement each makes: its quantum resource, its utility relative to the best available method, the number of quantum objects it reads, its readout, and its time resolution. The resource is quantized energy levels (Q0), coherence, the phase of a superposition (Q1), or entanglement or squeezing (Q2). A quantum method can add a second channel to the best existing method (Complementary) or measure the same quantity more precisely at the same cost to the sample (Advantaged). A Privileged method gives a result unavailable from any other method under stated constraints, such as inside a living cell. The one Privileged measurement in clinical research, MRI of xenon dissolved in lung tissue and blood, uses coherence (Q1), and so do the probes proposed as Privileged inside cells. So far, squeezed and entangled light (Q2) have sharpened measurements that classical microscopes already make, by a factor limited by optical loss in the sample. A squeezed-light Raman microscope gained 35\% in signal-to-noise ratio at a light dose set by photodamage.

Hyperpolarized xenon MRI was approved for lung imaging in 2022, twenty-five years after its first human image; MRI took about ten. Looking forward, within one to five years, hyperpolarized $^{13}$C MRI should reach the clinic, and a magnetometer helmet should be cleared by comparison with cryogenic magnetoencephalography, as a magnetometer for the heart already has been. Probes expressed by the cell itself have so far been read only as averages over many copies. The spin state of these probes lasts a microsecond or less at room temperature, and the optical readout averages over many cycles for seconds. Within five to ten years, an ensemble of expressed probes could report a chosen signaling event at one site in a cell. To read a single protein in the same period, the protein qubit has to gain at least 400-fold in sensitivity per molecule. In ten to twenty years, wearable magnetoencephalography could become standard of care, and at the pace of earlier methods a probe that a patient's cells express would take about two decades to reach the clinic.

Among the quantum effects proposed in biology, proton and electron tunneling in proteins are established. A functional role for coherence in photosynthesis, radical-pair magnetoreception in birds at the strength of the Earth's field, and reported effects of magnesium isotopes on biochemistry are contested. Isotope differences of xenon in anesthesia and of lithium in neural signaling are emerging, and nuclear-spin processing in the brain is speculative. Spin control has not yet been carried through to a gene or a behavior. An experimenter can alter spin dynamics inside a living system with a radio-frequency (RF) field or by substituting one isotope for another. A change in gene expression or neural activity under that intervention would show that the response depends on spin. For physicists who study open quantum systems, a living cell supplies an environment that metabolism drives and that cannot be removed, and the noise spectrum that a spin probe records reports the state of the cell.

Within ten to twenty years, we expect an experiment to show that an RF field acting on a spin-dependent reaction controls a chosen cellular pathway. For results from different laboratories to be comparable, every report of quantum sensing in biology should state the quantum resource it uses, the method it is compared with, and the dose, time, and apparatus of the comparison. Shared instrument facilities and joint training in e.g. spin physics and cell biology would shorten the time biology laboratories need to adopt these probes. Similar joint interdisciplinary training programs across physics, biology, and medical research with a quantum focus would be highly productive.

This Roadmap poses 32 open problems in seven areas of research: neuroscience, metabolism, pathological processes and treatment, cell and molecular biophysics, measurement and control of biomolecules, quantum biology, and open quantum systems in living matter. Quantum biotechnology is a rapidly growing field with transformative potential in biology, medicine, and physics, as we have shown throughout this Roadmap. We hope these open problems will spark many new research programs by providing a useful leaping off point for those wishing to enter this exciting field.

\begin{acknowledgments}
This work was initiated during the summer program New Challenges in Nanoscale Biophysics at the Aspen Center for Physics, which is supported by National Science Foundation grant PHY-2210452 and by a grant from the Simons Foundation (1161654, Troyer). We thank Clare C. Yu for discussions and for suggesting SQUID-detected ultralow-field MRI as an example, and Grace Hwang (NIH) for reviewing the manuscript and suggesting sodium MRI. LDC thanks the Institute of Science and Technology Austria for hospitality and Maksym Serbyn for hosting him during the sabbatical in which this work was completed.

This material is based upon work supported by the National Science Foundation under Grant Nos. PHY-2515059 (LDC) and, through the Quantum Leap Challenge Institute QuBBE, OMA-2121044 (PCM) and 2553576 (ATP and JS). Further support came from the US National Institutes of Health (U24TR004440, IAA; R35-GM141930, QC; R35GM162238, RHG; UL1TR002389, JS; R35GM147229, JRW; R35GM119537, WPW); the European Research Council, under the European Union's Horizon 2020 research and innovation programme (grant agreement No. 948049, DBB) and via Synergy grant HyperQ (856432, MBP); the Air Force Office of Scientific Research (FA9550-22-1-0047, FA9550-20-1-0391, and FA9550-24-1-0286, WPB); the Australian Research Council Centre of Excellence in Quantum Biotechnology (QUBIC, CE230100021, WPB); the EU project C-QuENS (101135359, MBP); Germany's Excellence Strategy (EXC-2111, 390814868, DBB); and the Volkswagen Foundation (0200187, MBP). Support also came from the Morino Foundation for Molecular Science (KI), a Beckman Young Investigator Award (PK), the Google Academic Research Award program (LDC), and an International Excellence Fellowship of the Karlsruhe Institute of Technology during preparation of the manuscript (QC). IAA is a consultant to and member of the Scientific Advisory Board of Neurelis, Inc.

AI statement: The authors used Claude (Anthropic) for editing, literature search, and source checking, and take full responsibility for the content.

\end{acknowledgments}

\bibliography{refs}

\end{document}